\documentclass[manuscript,nonacm]{acmart}
\usepackage{booktabs}
\usepackage{tabularx}
\usepackage{array}
\usepackage{multirow}
\usepackage{xurl}
\usepackage{pifont}
\usepackage{tcolorbox}
\usepackage{colortbl}
\newtcolorbox{rqbox}{colback=blue!4,colframe=blue!45!black,boxrule=0.4pt,arc=1.5pt,left=5pt,right=5pt,top=3pt,bottom=3pt}
\newtcolorbox{answerbox}{colback=gray!8,colframe=gray!55!black,boxrule=0.4pt,arc=1.5pt,left=5pt,right=5pt,top=3pt,bottom=3pt}
\newcolumntype{Y}{>{\centering\arraybackslash}X}
\AtBeginDocument{}

\setcopyright{none}
\acmDOI{}
\renewcommand\footnotetextcopyrightpermission[1]{}

\begin{document}

\title{Beyond Left-to-Right: An Empirical Study of Diffusion Large Language Models for Code Comprehension}
\author{Jiahui Dong}
\affiliation{%
  \institution{School of Computer Science and Technology, Shandong University}
  \city{Qingdao}
  \state{Shandong}
  \country{China}}
\email{jiahuidong@mail.sdu.edu.cn}

\author{Yuxuan Cui}
\authornote{Joint second authors; these authors contributed equally.}
\affiliation{%
  \institution{School of Political Science and Public Administration, Shandong University}
  \city{Qingdao}
  \state{Shandong}
  \country{China}}
\email{yuxuancui@mail.sdu.edu.cn}

\author{Haoran Liu}
\authornotemark[1]
\affiliation{%
  \institution{School of Political Science and Public Administration, Shandong University}
  \city{Qingdao}
  \state{Shandong}
  \country{China}}
\email{haoranliu@mail.sdu.edu.cn}

\author{Zhen Yang}
\authornote{Corresponding author.}
\correspondingauthor
\affiliation{%
  \institution{School of Computer Science and Technology, Shandong University}
  \city{Qingdao}
  \state{Shandong}
  \country{China}}
\email{zhenyang@sdu.edu.cn}

\renewcommand{\shortauthors}{Dong et al.}

\begin{abstract}
In recent years, Large Language Models (LLMs) have rapidly dominated the code comprehension field and have been widely deployed for relevant tasks owing to their massive pretraining knowledge and tremendous scales.
Nonetheless, all of them follow an AutoRegressive (AR) fashion in content generation, emitting tokens from left to right.
This scheme has two limitations for code comprehension: \ding{182}~sequential commitment fixes early wording, making evidence dispersed across control flow, data dependencies, and code changes hard to coordinate, and \ding{183}~token-by-token decoding intuitively demonstrates low efficiency. Diffusion LLMs (dLLMs) instead iteratively denoise masked sequences, offering a flexible generation order and parallel prediction of many positions. Promising results have been reported for diffusion-based code generation, but generating new code differs from explaining existing code, and whether these benefits transfer to comprehension has not been systematically studied.

To fill this gap, this paper presents a systematic empirical study of dLLMs for code comprehension. The study compares 9 dLLMs with 7 AR LLMs on diverse tasks, ranging from function-level Code Summarization (CS) and Commit Message Generation (CMG) to long-input/output code understanding, such as README Generation (RG) and Repository-level Question Answering (RQA). Our experiments examine generative quality, decoding sensitivity and efficiency, long code understanding, and agentic usage, yielding the following main findings. (1) On code summarization, the nine dLLMs outperform the seven AR models by 19.7\% in mean BLEU and 30.6\% in mean ROUGE-L. On commit message generation, the corresponding gains are 40.8\% in mean BLEU and 46.8\% in mean ROUGE-L. (2) No single decoding configuration works best for all models and tasks, and the number of denoising steps directly controls the trade-off between generative quality and cost. (3) dLLMs run faster than AR decoding with caching only under a small step budget, at a task-dependent cost in quality. (4) As input length grows beyond the models' respective nominal context windows, the evaluated open-weight dLLMs degrade more gracefully than the similarly sized AR baseline. However, for tasks requiring long output (e.g., the RG task), dLLMs and AR LLMs show complementary strengths, but both generate content shorter than the references.
(5) In agentic mode, exploitable tools substantially improve dLLMs' ability to understand the whole repository, bringing them close to the leading AR LLM.
\end{abstract}



\maketitle

\section{Introduction}\label{sec:introduction}

During software development and maintenance, understanding existing code requires substantial effort, creating a strong need for automated comprehension support~\cite{xia2018comprehension,sillito2006questions}. Code comprehension aims to establish what a program does, how its components interact, and why a change affects its behavior~\cite{storey2006theories}. Automating these activities can help developers obtain answers without manually tracing every relevant implementation detail. Over the past few years, Large Language Models (LLMs) have extended the possibilities for such assistance, from function-level summaries and descriptions of code changes to answers about unfamiliar repositories~\cite{sun2023summarization,lopes2024commit,liu2024repoqa}.
Code comprehension tasks mainly vary along two dimensions \cite{10589847,li2025longcodeu,11270016}. The first is the kind of input: static comprehension takes code in a single state, as in Code Summarization (CS)~\cite{lu2021codexglue,sun2023summarization,9463060} and Code Clone Detection (CCD)~\cite{8719895,11334474}, whereas dynamic comprehension takes a code change, in which the old and new versions of the code co-occur, as in Commit Message Generation (CMG)~\cite{tao2021mcmd,lopes2024commit,jiang2024context} and Just-In-Time Defect Prediction (JIT-DP)~\cite{kamei2013large,10589847}. The second is scale, from a single function with a one-sentence response to a whole repository with a long document or an interactive answer, such as README Generation (RG)~\cite{11186105,10.1145/3583780.3614744} and Repository-level Question Answering (RQA)~\cite{peng-etal-2026-swe,liu2024repoqa}.

Nowadays, because of massive training corpora and large-scale computational resources, Autoregressive (AR) LLMs (e.g., GPT, Qwen, Llama, etc.) have dominated the code comprehension field. They use Transformer decoders with causal attention, predicting each output token from the supplied input and the output prefix in an autoregressive manner~\cite{roziere2023codellama,guo2024deepseekcoder}.
Although their code comprehension performance is promising, two critical limitations still hinder AR LLMs' practicality and further advancement. \ding{182}~\textbf{Left-to-right commitment $\rightarrow$ limited coherence of the overall response.} Because the evidence is connected, how a response should begin often becomes clear only after the evidence at the other locations has been worked out. AR decoding, however, fixes every token before any later token is produced. Although an AR model can attend to the entire code prompt and plan its answer in advance, it cannot go back and adjust what it has emitted once later content shows what the opening should have said. An error or an unsuitable choice in an early part therefore stays in the output, and every later part is conditioned on it. Correcting an emitted span requires a separate revision procedure.
\ding{183}~\textbf{Token-wise prediction $\rightarrow$ high sequential decoding cost.} Each forward pass of an AR LLM typically advances generation by a single token on the condition of the whole prefix~\cite{leviathan2023speculative}. The resulting cost therefore accumulates with output length, which matters for long outputs (e.g., the RG task) and for interactive use, where developers wait for each response (e.g., the RQA task) ~\cite{liang2024usability,sergeyuk2025using}.

\begin{figure}[t]
  \centering
  \includegraphics[width=\linewidth]{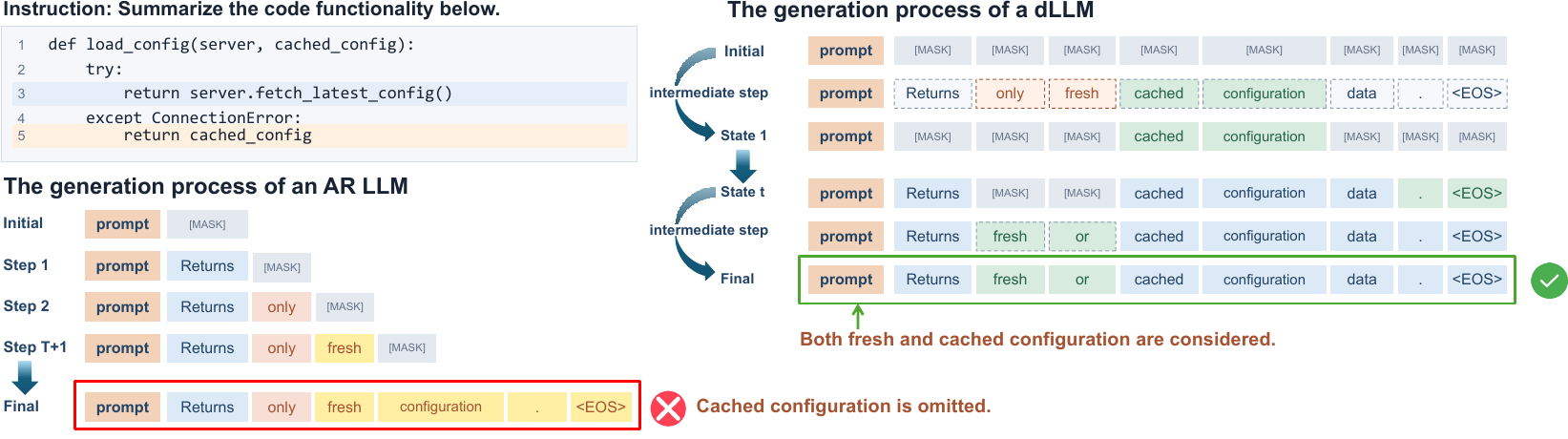}
  \caption{A comparison example of AR LLMs and dLLMs on summarizing code functionality.}
  \label{fig:revision-example}
  \Description{A function returns a fresh configuration on success and a cached one on error. The autoregressive example omits the fallback. The diffusion example revises its summary to include both outcomes.}
\end{figure}

Given the above limitations, researchers explored another alternative option in content generation, namely Diffusion large language models (dLLMs) \cite{nie2025llada,ye2025dream}.
Figure~\ref{fig:revision-example} contrasts the decoding paradigm of dLLMs with AR LLMs, intuitively showing two of their advantages.
\ding{182}~\textbf{Flexible generation order $\rightarrow$ potential for a coherent overall response.} Instead of committing tokens from left to right, a dLLM starts from a fully masked response and generates it non-autoregressively through iterative denoising. At each denoising step, it predicts tokens for the masked positions in the response and commits only a subset of them, typically those with the highest confidence; the remaining positions stay masked, and their predictions are recomputed in later steps. The committed positions need not be adjacent, so the order in which the response is built is not fixed in advance. Because attention is bidirectional, the tokens committed on both sides of a still-masked position can inform its prediction in later steps. A dLLM can thus settle the details that other parts depend on first and write the parts that depend on them afterwards, which addresses the first limitation of AR decoding.
Figure~\ref{fig:revision-example} illustrates how flexible generation can correct early predictions in code summarization. The function returns fresh configuration on success and cached configuration on connection failure. Both trajectories initially predict ``only fresh,'' incorrectly excluding the cached return path. AR decoding preserves this error once emitted. In contrast, the dLLM instead remasks the low-confidence candidates ``only'' and ``fresh'' while retaining ``cached configuration.'' Later predictions use the original prompt and retained context to fill the masked positions with ``fresh or,'' yielding a summary that covers both return paths.
\ding{183} \textbf{Parallel decoding $\rightarrow$ potential efficiency benefits.}
Because all masked positions are predicted simultaneously in every denoising step, a dLLM can resolve multiple response tokens in a single iteration rather than advancing strictly one token at a time. Although multiple denoising steps are still needed to progressively refine the generated content, the parallel decoding mechanism offers potential efficiency gains.

Existing studies of dLLMs on code are encouraging but are mainly in the code generation field: Under the same architecture and data setting, Stable-DiffCoder-8B-Instruct achieves better performance than its same-size AR counterpart on code reasoning, editing, and generation~\cite{fan2026stablediffcoder}. Li et al.~\cite{li2026exploring} report competitive code generation ability by dLLMs, and Zhang et al.~\cite{zhang2025dllmse} find that dLLMs outperform AR LLMs in both accuracy and latency across code generation, defect detection, program repair, and cross-file maintenance. However, in the field of code comprehension, the related studies are especially limited.
To fill this gap, this paper presents a systematic empirical study comparing 9 dLLMs with 7 AR LLMs across five corresponding Research Questions (RQs). Each RQ is introduced below with its motivation, the experiment designed to answer it, and its main findings.

\begin{rqbox}
\textbf{RQ1:} \textit{How do dLLMs perform in mainstream code comprehension tasks compared with AR LLMs?}
\end{rqbox}
To conduct a comprehensive experiment, the tasks in RQ1 cover both static and dynamic code understanding, i.e., Code Summarization (CS) and Commit Message Generation (CMG)~\cite{tao2021mcmd,lopes2024commit,jiang2024context}. The former explains what an existing implementation does~\cite{lu2021codexglue,sun2023summarization}, carrying single-state code snippets as inputs, while producing code comments as outputs. The latter contains code changes (i.e., code diffs)
as inputs, where both old and new versions of code snippets co-occur, and then explains how and why code changes occur.
For each code task, both Java and Python versions are included. Besides, we evaluate nine dLLMs and seven AR LLMs across open- and closed-source, general-purpose, and code-specialized models.
The results (Section~\ref{sec:rq1-effectiveness-on-code-comprehension}) show higher model-macro BLEU and ROUGE-L for the dLLMs with available results. The relative gains are 19.7\% and 30.6\% on CS, and 40.8\% and 46.8\% on CMG. Mercury Edit 2 leads the reported diffusion models on CMG. On CS, Dream-v0-Instruct-7B leads the dLLMs on BLEU and DreamOn-v0-7B leads on ROUGE-L.

\begin{rqbox}
\textbf{RQ2:} \textit{How do inference settings affect the effectiveness of dLLMs on code comprehension tasks?}
\end{rqbox}

dLLMs expose a series of decoding controls that AR LLMs do not have, such as the number of diffusion steps and the remasking strategy, and these choices can alter the generation order itself~\cite{gong2025diffucoder}. RQ2 varies five inference settings one at a time on both RQ1 tasks, including (1) the maximum generation length $L$, (2) the number of diffusion steps $S$, (3) the remasking strategy $R$, (4) the temperature $\tau$, and (5) the block length $B$ (defined in Section~\ref{sec:diffusion-large-language-models}).
The analysis in Section~\ref{sec:rq2-impact-of-inference-settings} shows that no configuration is optimal for every model, task, and metric. On the CS task, the preferred generation length differs across models, random remasking improves most models but can trade BLEU against ROUGE-L, and low-to-moderate temperatures perform best for the open-source models. Block-length effects are architecture-dependent, whereas five of six models reach their CMG metric maxima at 128 or 256 steps. The number of diffusion steps $S$ therefore controls a task- and metric-dependent trade-off between quality and cost.

\begin{rqbox}
\textbf{RQ3:} \textit{Does the parallel generation of dLLMs provide an inference-efficiency advantage over AR generation?}
\end{rqbox}

Code comprehension tools are useful only if they deliver outputs to developers at an acceptable cost and delay.  For dLLMs, predicting tokens in parallel per step promises such an efficiency advantage, but repeatedly denoising low-confidence positions also brings about extra cost.  As such, it is necessary to measure this trade-off in dLLMs and make a comparison with LLMs of sequential generation.
To achieve this, RQ3 includes three open-source dLLMs to compare with two AR LLMs of exactly the same scale, with and without KV caching, under varying $S$ and $L$.
As reported in Section~\ref{sec:rq3-computational-and-time-efficiency}, the step budget $S$ decides which paradigm is more efficient. When $S$ is large, as under the default configuration with $S=256$, cached AR decoding is more efficient, because a dLLM must repeatedly denoise the whole response: the dLLMs require far more computation than cached AR decoding and are also slower. When $S$ is small, the dLLMs become more efficient: with $S=16$, Stable-DiffCoder-8B-Instruct exceeds the throughput of every AR configuration. Fewer steps, however, also lower the output quality, and by how much depends on the task. On the CS task, ROUGE-L for several models peaks at only 16--64 steps, whereas the CMG task often favors a large step budget. The efficiency advantage of dLLMs is therefore largest for tasks that reach the required quality with few denoising steps.

\begin{rqbox}
\textbf{RQ4:} \textit{How well do dLLMs handle code comprehension tasks with long inputs or long outputs?}
\end{rqbox}

In practice, the code to understand is often much longer than a single function, and some outputs, such as repository documentation, are much longer than a sentence, as mentioned in Section~\ref{sec:introduction}. The short tasks used in RQ1--RQ3 cover neither case. RQ4 therefore extends the scale of code comprehension tasks: long-input code understanding, instantiated as the Code Unit Semantic Analysis (CUSA) task, in which a model must locate and extract the code unit that satisfies a natural-language requirement from a long code context, and README Generation (RG), a long-output task in which it must write the README of a complete repository. Section~\ref{sec:rq4-long-code-complex-changes-and-repository-documents} shows that, among the open-weight short-context models, the two dLLMs outperform the similarly sized AR baseline both within and beyond their respective nominal context windows. Both dLLMs achieve their highest bucket-level scores beyond these windows and subsequently degrade more gradually than the AR baseline. Among the proprietary long-context models, Claude Sonnet 4.5 outperforms Mercury 2 on long-code inputs that remain within both models' nominal context windows. As for the RG task, Claude Sonnet 4.5 and Mercury 2 each have their own pros and cons: the former generates READMEs with higher text overlap with the references, whereas Mercury 2 produces READMEs with a structure closer to the reference, stronger grounding in the repository code, and higher readability.
Nevertheless, both models struggle to generate exceptionally long outputs, even when the expected output length falls within their stated context window limits, indicating that long-output generation remains a challenge for both paradigms.
\begin{rqbox}
\textbf{RQ5:} \textit{How do dLLMs perform compared to AR LLMs on code comprehension tasks when operating in agentic mode?}

\end{rqbox}
Nowadays, LLMs are normally used in agentic mode within a harness framework, thereby achieving more powerful performance. Although the preceding RQs study dLLMs used individually, it is still unknown how they perform in an agentic manner.
RQ5 therefore selects the Repository Question Answering (RQA) task and compares State-Of-The-Art (SOTA) dLLMs (e.g., Mercury 2) with AR LLMs (e.g., Claude Sonnet 4.5). RQA is chosen because the evidence needed to answer a repository question is rarely provided in one prompt; models have to search for definitions, inspect related files, and revise their understanding to accomplish the task~\cite{sillito2006questions}, which is consistent with this RQ's evaluation purpose.
The results in Section~\ref{sec:rq5-tool-enabled-repository-agents} indicate that agentic mode improves Mercury 2 on most questions, mainly in correctness and completeness, and brings it within a small margin of Claude Sonnet 4.5. Causal questions benefit least, indicating that explaining implicit design rationale remains difficult even with access to the repository.

Building on these results, Section~\ref{sec:future-work} outlines directions for future research, including task- and cost-aware inference configuration, adaptive output length for long documents, dLLM-based repository agents, and controlled comparisons between the two paradigms.
The key contributions of this paper are as follows:
\begin{itemize}
  \item
  To the best of our knowledge, this is the first systematic study researching on the effectiveness of dLLMs in code comprehension.
  \item We conducted extensive experiments to make comparisons between dLLMs and AR LLMs across diverse code comprehension tasks, programming languages, and both individual and agentic modes.
  \item
  We revealed a series of critical findings on the effectiveness, inference settings, and efficiency of dLLMs that can guide researchers and developers in their practical usage.
  \item
  We open-sourced all the code, data, and results in \cite{dong2026dllm} for future replication.
\end{itemize}

\section{Background and Related Work}\label{sec:background-and-related-work}

\subsection{Code Comprehension}\label{sec:code-comprehension-and-long-context-tasks}

Code comprehension is an essential and time-consuming activity in software development and maintenance \cite{10.1145/2622669,xia2018comprehension}. As revealed by Xia et al. \cite{xia2018comprehension}, developers spend approximately 58\% of their time on code comprehension, including exploring and searching software artifacts, and reading relevant source code and/or documentation. To relieve the development load, a series of tools have been invented to automatically produce explanations or insights about code structure, behavior, and intent via program analysis, thereby supporting developers’ understanding \cite{lu2021codexglue,li2025longcodeu,10.1145/2622669}.
Automated code comprehension spans a broad range of tasks, including code summarization \cite{iyer2016summarizing,hu2018deepcom}, commit message generation \cite{jiang2017commit,tao2021mcmd}, code search \cite{husain2019codesearchnet}, code question answering \cite{cai2026sweqapro}, documentation generation \cite{luo2024repoagent,patchedcodesreadme}, and software defect prediction~\cite{lu2021codexglue,husain2019codesearchnet}. These tasks differ in the unit of code they consider, from static code states to dynamic code changes and from a single function to a whole repository. Besides, they also differ in the form of their output, from a one-sentence summary to a long document or an interactive answer.
This study does not cover the whole space. It selects representative tasks, and their research progress is reviewed below.

\textbf{Code summarization.} Early research deems a single function as a code summarization unit and treats it as translation from code to Natural Language (NL)~\cite{9463060,10.1145/3832279}. Iyer et al.~\cite{iyer2016summarizing} introduced CODE-NN, an attention-based recurrent model that generates summaries for C\# snippets and SQL queries. Hu et al.~\cite{hu2018deepcom} proposed DeepCom, which feeds a serialized abstract syntax tree to a sequence-to-sequence model to capture code structure, and Ahmad et al.~\cite{ahmad2020transformer} showed that a Transformer with relative position encoding outperforms these recurrent models. With the development of pre-training technologies, pre-trained code models then became dominant in this field~\cite{lu2021codexglue}: CodeBERT~\cite{feng2020codebert} pre-trains a bimodal encoder on NL and code, CodeT5~\cite{wang2021codet5} uses an identifier-aware encoder-decoder, and UniXcoder~\cite{guo-etal-2022-unixcoder} leverages multimodal information such as abstract syntax trees and code comments to support both code understanding and generation tasks.
In the era of LLMs, considering their much more powerful ability, more exploration emerges.
For example, Sun et al.~\cite{sun2025source} for the first time conduct a systematic study of code comprehension with SOTA LLMs, finding that GPT-4-based judging best matches human assessment on code comprehension. Ahmed et al. \cite{10.1145/3597503.3639183} propose ASAP, which automatically injects program-analysis facts (repository info, tagged identifiers, data-flow graphs) into few-shot prompts, significantly improving code summarization quality.

\textbf{Commit message generation.} In Open-Source Software (OSS) development, commit messages are critical for aligning developers' understanding of code changes. Jiang et al.~\cite{jiang2017commit} framed commit message generation as Neural Machine Translation (NMT) from a code diff to NL. Liu et al.~\cite{liu2018nngen} later showed that much of the reported performance of the above NMT approach came from noisy, and its generative efficiency is quite low. As such, they proposed NNGen based on the nearest-neighbor algorithm, surpassing the NMT approach substantially in terms of both efficacy and efficiency.
Later on, in the era of LLMs,
Lopes et al.~\cite{lopes2024commit} report that LLMs produce useful explanations of changes and outperform earlier task-specific methods. Jiang et al.~\cite{jiang2024context} improve LLM-generated messages by selecting relevant surrounding code through program dependencies. Xue et al. \cite{10713474} leverage a two-step filtering to accelerate the retrieval procedure for LLMs, thereby enhancing the practicality of in-context learning for the commit message generation task.

\textbf{Long code and repository-level comprehension.}
Language models in the early stage are limited to their context windows; many long code tasks have to be truncated before being shipped to them for inference. Therefore, addressing information loss from truncated inputs is a prominent challenge at that time. For example, Hu et al.~\cite{hu2024sea} put forward SEA to aggregate code-block representations, while Zhang et al.~\cite{zhang2024hirope} propose HiRoPE to extend LLM context lengths through hierarchical position encoding. As LLMs' context windows expanded, it became important to distinguish the ability to accept longer code from the ability to understand it.
To achieve this, Liu et al.~\cite{liu2024repoqa} therefore introduced RepoQA, which evaluates function localization from natural-language descriptions. Because localization alone offered limited coverage, Li et al.~\cite{li2025longcodeu} proposed LongCodeU, a benchmark that assesses multiple understanding dimensions, including analysis of code unit semantics and code unit data flow.
In the agent era, agents can leverage tools to explore much larger repositories or context. To assess their ability boundary in code comprehension, Wang et al.~\cite{wang2025repomaster} and Cai et al.~\cite{cai2026sweqapro} introduced RepoMaster and SWE-QA-Pro one after another for grounded repository question answering.
Although researchers have spent a lot of effort studying automated code comprehension during the last several decades, including both benchmarks and approaches, very few of them paid attention to dLLMs' ability in this field. Considering the theoretical advantages of dLLMs mentioned in Section \ref{sec:introduction}, investigating their effectiveness on code comprehension is highly motivated.

\subsection{Autoregressive Large Language Models}\label{sec:autoregressive-large-language-models}

AutoRegressive (AR) generation is the predominant paradigm for LLMs. An AR LLM models a target sequence $Y = \{y_1, y_2, \ldots, y_L\}$ by producing one token at a time from left to right, conditioning each token on the input and the generated prefix. This process is formalized by the chain rule of probability:
\begin{equation}
  p(Y \mid X) = \prod_{i=1}^{L} p(y_i \mid y_{<i}, X),
  \label{eq:ar}
\end{equation}
where $X$ denotes the input context and $y_{<i}$ denotes the tokens preceding position $i$.

The current AR LLMs descend from a line of decoder-only Transformers. They introduce self-attention, and their decoder uses causal attention, where each position attends only to earlier positions, allowing training with the objective in Equation~(\ref{eq:ar}) ~\cite{vaswani2017attention}. GPT~\cite{radford2018gpt} pre-trained such a decoder-only Transformer on unlabeled text with next-token prediction and fine-tuned it for downstream tasks, establishing the paradigm of Pre-trained Language Models (PLMs). GPT-2~\cite{radford2019gpt2} scaled this model and showed that tasks without fine-tuning can be performed zero-shot with nearly SOTA performance, and GPT-3~\cite{brown2020gpt3} further scaled its parameters to 175B and showed that the model can learn more complex tasks from a few examples. Later on, Codex~\cite{chen2021codex} fine-tuned GPT-3 on public GitHub code and introduced the HumanEval benchmark, marking the beginning of code LLMs.
GPT-4~\cite{openai2023gpt4} introduced multimodal image-and-text understanding, GPT-5~\cite{openai2025gpt5} unified fast and reasoning models under a real-time router, and GPT-6 Astra~\cite{openai2026gpt6astra} emerged as the most capable and aligned model of OpenAI to date.

Open models then diversified in data and architecture. LLaMA series ~\cite{touvron2023llama,touvron2023llama2} showed that smaller models trained on more tokens can rival much larger ones.
StarCoder~\cite{li2023starcoder} is a 15.5B model trained on permissively licensed code from The Stack with an 8K context, a fill-in-the-middle (FIM) objective~\cite{bavarian2022fim}, and multi-query attention. Code Llama~\cite{roziere2023codellama} continues the pretraining of Llama~2 on code and adds infilling and long-context fine-tuning; DeepSeek-Coder~\cite{guo2024deepseekcoder} is trained from scratch on repository-level code with FIM, and Qwen2.5-Coder~\cite{hui2024qwen25coder} continues the pretraining of Qwen2.5 on 5.5T tokens of code-centric data. Recent general models increase capacity through sparse Mixture-Of-Experts (MoE) architectures and new training objectives. DeepSeek-V3~\cite{deepseekai2024deepseekv3} is an MoE model with 671B total and 37B activated parameters that uses multi-head latent attention and a multi-token prediction objective, Kimi K2~\cite{moonshot2025kimik2} is an MoE model with 1T total and 32B activated parameters trained with the MuonClip optimizer, and Qwen3~\cite{yang2025qwen3} unifies a reasoning (thinking) mode and a direct-answer mode in one model.

Across this timeline, the decoding mechanism has remained the same: each output token is predicted from the input and the generated prefix. This mature formulation supports Key-Value (KV) caching and broad deployment, but decoding remains sequential. The AR LLMs evaluated in this study are drawn from this lineage and are introduced in Section~\ref{sec:studied-models}.

\subsection{Diffusion Large Language Models}\label{sec:diffusion-large-language-models}

Masked dLLMs learn to reconstruct corrupted token sequences and generate by repeatedly selecting and updating masked positions. We introduce the basic masked diffusion training objective used by LLaDA~\cite{nie2025llada}. Other dLLMs follow related formulations but may differ in loss weighting, masking schemes, or prediction targets. During training, an original sequence $Y^0 = (y_1^0, \ldots, y_L^0)$ is corrupted into $Y^t$ at noise level $t \in [0,1]$ by masking each token independently:
\begin{equation}
  q(y_i^t \mid y_i^0) =
  \begin{cases}
    1 - t, & \text{if } y_i^t = y_i^0, \\
    t, & \text{if } y_i^t = \texttt{[MASK]},
  \end{cases}
  \label{eq:mask}
\end{equation}
where, \texttt{[MASK]} denotes a special token. The model uses a Transformer with bidirectional attention to predict the original tokens from the corrupted sequence. Its pre-training objective is a time-weighted cross-entropy
loss computed only on masked positions:
\begin{equation}
  \mathcal{L}_{\mathrm{diff}}(\theta)
  =
  -\mathbb{E}_{Y^0,t,Y^t}
  \left[
    \frac{1}{t}
    \sum_{i=1}^{L}
    \mathbf{1}\!\left[y_i^t = \texttt{[MASK]}\right]
    \log p_{\theta}(y_i^0 \mid Y^t)
  \right],
  \label{eq:diffusion_loss}
\end{equation}
where $Y^0$ is drawn from the training data, $t \sim \mathcal{U}(0,1)$, and $Y^t$ is obtained through the forward masking process in Equation~\eqref{eq:mask}. The indicator $\mathbf{1}[\cdot]$ restricts the loss to masked positions.

During inference, masked dLLMs generate responses through iterative denoising conditioned on the supplied prompt. At each step, the model predicts tokens at masked positions and retains selected predictions according to a remasking strategy, leaving unresolved positions masked for later steps. Many models use a predefined response length, while block-wise methods generate successive blocks and denoise within each block. Variable-length methods such as DreamOn-v0-7B additionally expand or contract the sequence during generation~\cite{wu2026dreamon}.

Diffusion models for text developed in several stages. D3PM~\cite{austin2021d3pm} formulated diffusion directly over discrete tokens, including the absorbing \texttt{[MASK]} state on which current masked dLLMs build. Diffusion-LM~\cite{li2022diffusionlm} instead diffused continuous word embeddings and demonstrated controllable text generation, and CodeFusion~\cite{singh2023codefusion} applied continuous diffusion to natural-language-to-code generation. These early models were small and lagged behind AR models in likelihood. SEDD~\cite{lou2024sedd} and MDLM~\cite{sahoo2024mdlm} narrowed this gap with improved training objectives and showed that masked diffusion is a simple and competitive formulation. Masked diffusion was then scaled to the size of current LLMs along two routes. LLaDA~\cite{nie2025llada} trained an 8B model from scratch on 2.3T tokens, and LLaDA-1.5~\cite{zhu2025llada15} added preference optimization. DiffuLLaMA~\cite{gong2025diffullama} showed that a pretrained AR model can be adapted into a dLLM with far less training, and Dream~\cite{ye2025dream} adapted Qwen2.5-7B in this way. Code dLLMs followed both routes: DiffuCoder~\cite{gong2025diffucoder} and Dream-Coder~\cite{xie2025dreamcoder} are adapted from Qwen2.5-Coder-7B, DreamOn~\cite{wu2026dreamon} adds variable-length infilling, and Stable-DiffCoder~\cite{fan2026stablediffcoder} adapts Seed-Coder-8B with block-diffusion continual pretraining. Block diffusion~\cite{arriola2025blockdiffusion} interpolates between AR and full-sequence diffusion by generating blocks from left to right and denoising within each block, which also allows completed blocks to be cached. Commercial dLLMs appeared in parallel: Mercury~\cite{khanna2025mercury} demonstrated high-throughput diffusion models for code, and its successors Mercury 2~\cite{inception2026mercury2} and Mercury Edit 2~\cite{hasanaliyev2026mercuryedit2} target general use with tool calling and latency-sensitive code editing, respectively. Training-free acceleration methods such as Fast-dLLM~\cite{wu2025fastdllm} and dKV-Cache~\cite{ma2025dkvcache} further reduce the cost of repeated denoising.

\subsection{Diffusion Large Language Models on Code Intelligence}\label{sec:research-gap}

Within software engineering, empirical studies of dLLMs have so far focused on tasks whose output is code. Li et al.~\cite{li2026exploring} study dLLMs for code generation on function-level benchmarks such as HumanEval~\cite{chen2021codex}, MBPP~\cite{austin2021program}, and LiveCodeBench~\cite{jain2025livecodebench}, and analyze the influence of inference settings and the efficiency of diffusion decoding.
Zhang et al.~\cite{zhang2025dllmse} compare a commercial dLLM with an AR LLM on code generation, defect detection, program repair, and cross-file maintenance. Defect detection does require understanding code, but it is posed as classification, and the study contains no task that explains code in natural language; its authors list code summarization and documentation generation as future work. The remaining work on dLLMs for code, reviewed in Section~\ref{sec:diffusion-large-language-models}, proposes new models or acceleration methods for code generation.
Nevertheless, as mentioned in Section \ref{sec:introduction}, dLLMs have lots of theoretical advantages in code comprehension, making it highly motivated to conduct a systematic study in this area.

\section{Study Design}\label{sec:study-design}

\subsection{Overview and Research Questions}\label{sec:research-questions}

\begin{figure*}[t]
  \centering
  \includegraphics[width=\textwidth]{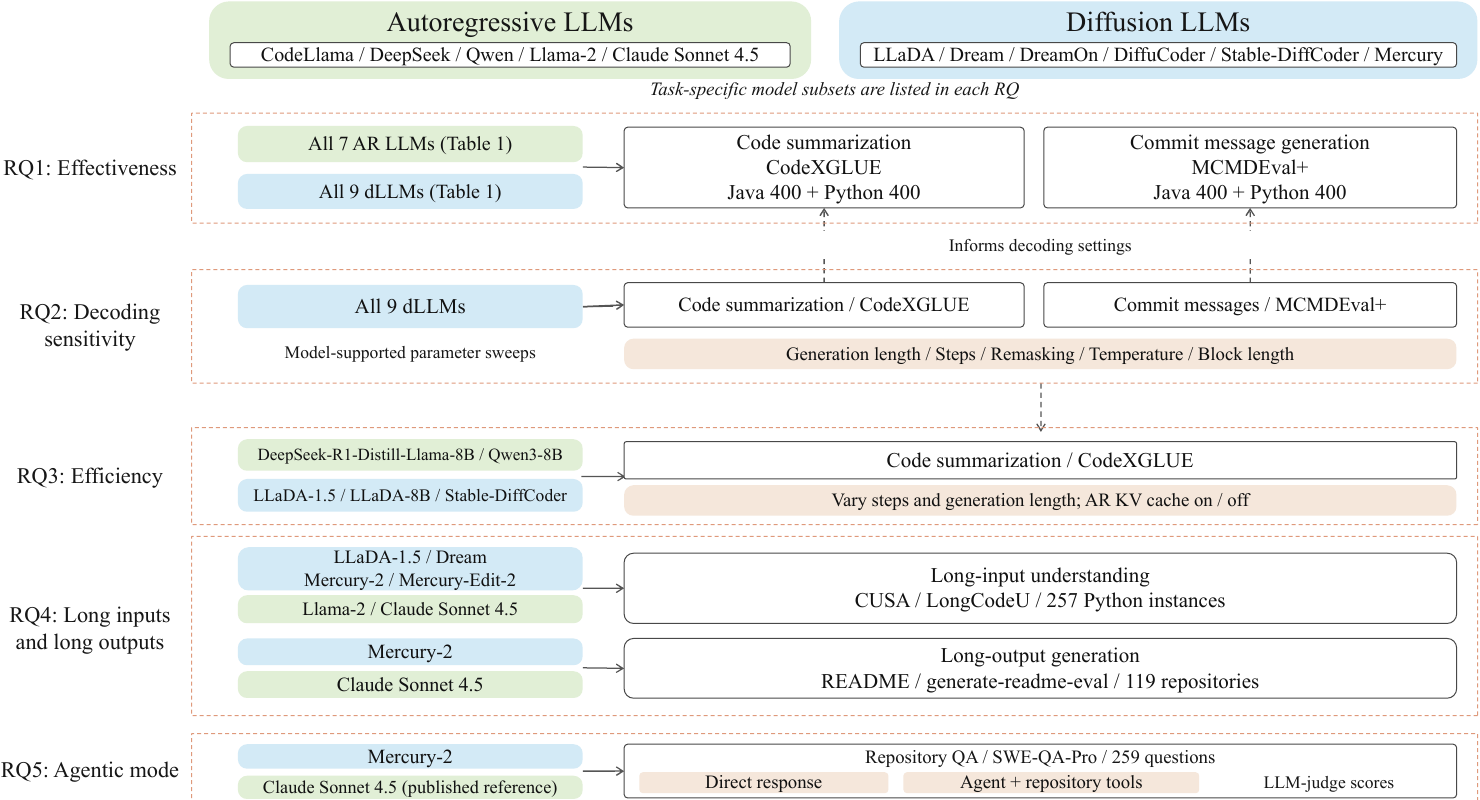}
  \caption{Overview of the study design and evidence flow for RQ1--RQ5.}
  \label{fig:study-overview}
  \Description{A flow diagram connecting the five research questions with the evaluated model groups, tasks, datasets, inference configurations, and evaluation metrics.}
\end{figure*}

Figure~\ref{fig:study-overview} presents an overview of the study. We propose five Research Questions (RQs) below to assess the potential of dLLMs for code comprehension and make comparisons with corresponding AR LLMs.

\noindent\textbf{RQ1 (Effectiveness): How do dLLMs perform in mainstream code comprehension tasks compared with AR LLMs?}
Effectiveness is the cornerstone of the comparison between dLLMs and AR LLMs on code comprehension. As such, this RQ aims to assess their performance on diverse code comprehension tasks in terms of quality metrics listed in Section \ref{sec:evaluation-metrics}, e.g., BLEU and ROUGE-L.

\noindent\textbf{RQ2 (Decoding sensitivity): How do inference settings affect the effectiveness of dLLMs on code-comprehension tasks?} dLLMs expose decoding controls that AR LLMs do not have, but their effects have not been studied for code comprehension. RQ2 examines their influence and determines the best configurations for other RQs.

\noindent\textbf{RQ3 (Efficiency): Does the parallel generation of dLLMs provide an inference-efficiency advantage over AR generation?} Comprehension support is often interactive, so an output is useful only if it arrives at an acceptable cost and delay. Predicting tokens in parallel promises such an advantage, but repeatedly denoising low-confidence positions also brings about extra costs, so whether the advantage materializes in practice is an open question.

\noindent\textbf{RQ4 (Scaling experiments): How well do dLLMs handle code comprehension tasks with long inputs or long outputs?} The code that developers need to understand is often far longer than a single function, and some code comprehension tasks, such as repository documentation generation, are far longer than a sentence. RQ4 examines whether the behavior observed on short tasks persists as the input or the output grows.

\noindent\textbf{RQ5 (Agentic mode): How do dLLMs perform compared to AR LLMs on code comprehension tasks when operating in agentic mode?}
LLMs integrated in an Agent Harness can unleash more powerful capabilities. This RQ investigates whether such performance improvement also applies to dLLMs with current SOTA Agent Harnesses, and how they compare with AR LLMs on code comprehension tasks.

\subsection{Studied LLMs}\label{sec:models-datasets}\label{sec:studied-models}

The evaluated models are selected according to three criteria. First, open-source candidates are restricted to models with roughly 7B--8B parameters whose weights are publicly available and can be executed locally, which improves comparability among models and supports reproducibility. Second, the selected models span general-purpose and code-specialized models as well as different dLLM families and training routes.
Third, where possible, a dLLM and an AR LLM that share the same initialization are both included, so that part of the comparison holds the pretrained weights fixed. Closed-source models are additionally included as high-performance references rather than as size-matched baselines. Table~\ref{tab:studied-models} summarizes the models.

\begin{table*}[t]
\centering
\caption{Studied LLMs in this paper}
\label{tab:studied-models}
\scriptsize
\setlength{\tabcolsep}{2.5pt}
\renewcommand{\arraystretch}{1.15}
\begin{tabularx}{\textwidth}{@{}
>{\centering\arraybackslash}p{0.09\textwidth}
>{\raggedright\arraybackslash}p{0.05\textwidth}
>{\centering\arraybackslash}p{0.1\textwidth}
>{\raggedright\arraybackslash}X
>{\centering\arraybackslash}p{0.04\textwidth}
>{\raggedright\arraybackslash}p{0.21\textwidth}
>{\centering\arraybackslash}p{0.13\textwidth}
>{\centering\arraybackslash}p{0.12\textwidth}@{}}
\toprule
\textbf{Type} & \textbf{Domain} & \textbf{Open Weights} & \textbf{Model} & \textbf{Scale} & \textbf{Initialization} & \textbf{Context Window} & \textbf{Training Data Size} \\
\midrule
\multirow{9}{=}{\centering Diffusion} & General & Yes & LLaDA-8B-Instruct & 8B & From scratch & 4k tokens & 2.3T tokens \\
& General & Yes & LLaDA-1.5 & 8B & LLaDA-8B-Instruct & 4k tokens & 2.3T tokens \\
& General & Yes & Dream-v0-Instruct-7B & 7B & Qwen2.5-7B (AR) & 2k tokens & 580B tokens \\
& Code & Yes & Dream-Coder-v0-Instruct-7B & 7B & Qwen2.5-Coder-7B (AR) & 32k tokens & 322B tokens \\
& Code & Yes & DreamOn-v0-7B & 7B & Dream-Coder-v0-Base-7B & 2k tokens & $\sim$110K pairs$^{*}$ \\
& Code & Yes & Stable-DiffCoder-8B-Instruct & 8B & Seed-Coder-8B (AR, pre-annealing$^{\dagger}$) & 8k tokens & 1.3T tokens \\
& Code & Yes & DiffuCoder-7B-cpGRPO & 7B & Qwen2.5-Coder-7B (AR) & 4k tokens & 130B tokens \\
& General & No & Mercury 2 & -- & -- & 128k tokens & -- \\
& Code & No & Mercury Edit 2 & -- & -- & 32k tokens & -- \\
\midrule
\multirow{7}{=}{\centering Autoregressive} & General & Yes & DeepSeek-R1-Distill-Llama-8B & 8B & -- & 128k tokens & $>$15T tokens \\
& General & Yes & Qwen3-8B & 8B & -- & 32k tokens & 36T tokens \\
& General & Yes & Llama-2-7b-chat-hf & 7B & -- & 4k tokens & 2T tokens \\
& Code & Yes & CodeLlama-7b-Instruct-hf & 7B & -- & 16k tokens & 500B tokens \\
& Code & Yes & deepseek-coder-6.7b-instruct & 6.7B & -- & 16k tokens & 2T tokens \\
& Code & Yes & Qwen2.5-Coder-7B-Instruct & 7B & -- & 32k tokens & 5.5T tokens \\
& General & No & Claude Sonnet 4.5 & -- & -- & 200k tokens & -- \\
\bottomrule
\end{tabularx}
\smallskip
\begin{minipage}{\textwidth}
\scriptsize
\textit{Note:} The \textit{Open Weights} column reports only whether model weights are publicly available. Context window sizes are measured in tokens. Initialization is reported only for diffusion models. $^{*}$DreamOn-v0-7B was fine-tuned on approximately 110K Python instruction--solution pairs. $^{\dagger}$Stable-DiffCoder-8B-Instruct was initialized from a Seed-Coder-8B checkpoint saved before learning-rate annealing, then underwent diffusion continual pretraining and supervised fine-tuning.
\end{minipage}
\end{table*}

\subsubsection{Diffusion LLMs}
Nine dLLMs from five families are evaluated. All of them use a Transformer with bidirectional attention trained with a masked diffusion objective (Section~\ref{sec:diffusion-large-language-models}), but they differ in how their weights are obtained and in what they are post-trained for.

\noindent\textbf{LLaDA.} (1) LLaDA-8B-Instruct is trained from scratch with the masked diffusion objective on 2.3T tokens and then supervised fine-tuned on 4.5M instruction pairs~\cite{nie2025llada}. It therefore represents dLLMs that inherit nothing from an AR model. (2) LLaDA-1.5 starts from LLaDA-8B-Instruct and adds Variance-Reduced Preference Optimization (VRPO), which aligns the model with human preferences while reducing the variance of the diffusion likelihood estimate~\cite{zhu2025llada15}.

\noindent\textbf{Dream.} (3) Dream-v0-Instruct-7B represents the adaptation route: it is initialized from the AR model Qwen2.5-7B and continues training with the diffusion objective, keeping the architecture of the AR model and predicting each masked token at a shifted position so that the pretrained weights can be reused~\cite{ye2025dream}. (4) Dream-Coder-v0-Instruct-7B applies the same route to code: it is adapted from Qwen2.5-Coder-7B with continued training on code-centric data and supports flexible generation order and infilling~\cite{xie2025dreamcoder}. (5) DreamOn-v0-7B extends Dream-Coder-v0-Base-7B with special tokens that expand or contract masked spans, enabling variable-length code infilling~\cite{wu2026dreamon}.

\noindent\textbf{DiffuCoder.} (6) DiffuCoder-7B is adapted from Qwen2.5-Coder-7B through continued training on 130B tokens of code. (7) DiffuCoder-7B-cpGRPO further applies instruction tuning and coupled-GRPO, a reinforcement-learning method that samples complementary masks to estimate token likelihoods for diffusion models~\cite{gong2025diffucoder}. Because Qwen2.5-Coder-7B is also one of the evaluated AR LLMs, DiffuCoder-7B-cpGRPO and Dream-Coder-v0-Instruct-7B form same-initialization pairs with an AR baseline; the two sides still differ in post-training data.

\noindent\textbf{Stable-DiffCoder.} (8) Stable-DiffCoder-8B-Instruct is adapted from the AR code model Seed-Coder-8B and reuses its architecture, data, and training pipeline. It adds a block-diffusion continual pretraining stage, in which the response is generated block by block and denoised within each block, together with a warmup and a block-wise clipped noise schedule that stabilize training~\cite{fan2026stablediffcoder}.

\noindent\textbf{Mercury.} Mercury is a commercial diffusion-model family developed by Inception Labs~\cite{khanna2025mercury}. (9) Mercury 2 is a general-purpose diffusion model that supports long-context generation and native tool use~\cite{inception2026mercury2}, and Mercury Edit 2 is a code-oriented model designed for latency-sensitive code editing and next-edit prediction~\cite{hasanaliyev2026mercuryedit2}. Their parameter counts and training data are not disclosed, so both serve as performance references for current commercial dLLMs.

\subsubsection{Autoregressive LLMs}
Six open-weight AR LLMs of similar parameter scales are selected from three families, one general-purpose and one code-specialized model per family, so that both domains are covered within each family. A closed-source AR model is additionally included as a reference. All AR models are decoder-only Transformers with causal attention trained with next-token prediction (Section~\ref{sec:autoregressive-large-language-models}).

\noindent\textbf{Qwen.} (1) Qwen3-8B is a general-purpose dense model that unifies a reasoning (thinking) mode and a direct-answer mode~\cite{yang2025qwen3}. (2) Qwen2.5-Coder-7B continues the pretraining of Qwen2.5 on 5.5T tokens of code-centric data with a fill-in-the-middle objective~\cite{hui2024qwen25coder}; it is also the initialization of DiffuCoder-7B-cpGRPO and Dream-Coder-v0-Instruct-7B.

\noindent\textbf{DeepSeek.} (3) DeepSeek-R1-Distill-Llama-8B is a Llama-based model fine-tuned on reasoning data generated by DeepSeek-R1~\cite{deepseekai2025deepseekr1}. (4) deepseek-coder-6.7b-instruct is trained from scratch on repository-level code with next-token prediction and fill-in-the-middle objectives~\cite{guo2024deepseekcoder}.

\noindent\textbf{Llama.} (5) Llama-2-7b-chat-hf is the chat version of Llama~2, aligned through supervised fine-tuning and RLHF, with a 4K context window~\cite{touvron2023llama2}. (6) CodeLlama-7b-Instruct-hf continues the pretraining of Llama~2 on code and adds infilling, long-context fine-tuning, and instruction tuning~\cite{roziere2023codellama}.

\noindent\textbf{Claude.} (7) The closed-source Claude Sonnet 4.5 serves as a high-performance AR reference~\cite{anthropic2025claudesonnet45}. Its architecture and training data are not disclosed.

\subsection{Studied Tasks}\label{sec:studied-tasks}\label{sec:benchmark-selection}

As mentioned in Section~\ref{sec:code-comprehension-and-long-context-tasks}, code comprehension covers various tasks. This study selects five representative ones: two function-level tasks for static and dynamic code understanding, two long-input tasks, and one long-output task. Each task is introduced below together with its benchmark, and Table~\ref{tab:task-statistics} summarizes the statistics of the data used.

\begin{itemize}
    \item \textbf{Code Summarization (CS).} Given a function, the CS task requires a model to generate a concise NL description of what the function does. It evaluates the model's performance on static code understanding, as the given code snippet is in a single state. The task evaluates static code understanding, because the NL description depends only on the fixed implementation.  To carry out the experiments with a controllable scale, we select the CS dataset from CodeXGLUE~\cite{lu2021codexglue} and randomly sample 400 Java and 400 Python instances for assessment.
    \item \textbf{Commit Message Generation (CMG).} Given a code change (i.e., code diff), the CMG task dictates the model to generate a commit message describing what the change does and, where possible, why \cite{tian2022makes}. The task evaluates dynamic code understanding because the model must interpret the added and deleted lines in relation to their unchanged context and infer the intent behind the modification, rather than relying on the post-change code alone.
We adopted the latest multilingual CMG dataset, namely MCMDEval+ \cite{10713474}, for experiments, which consists of manually assessed high-quality CMG samples extracted from open-source Version Control Systems (VCSs). MCMDEval+ strictly follows the requirements of practitioners \cite{tian2022makes,li2023commit} and ensures all samples contain both ``What'' and ``Why'' information.
Following the CS task, we randomly sampled 400 Java and 400 Python instances from MCMDEval+ for experiments.
    \item \textbf{Code Unit Semantic Analysis (CUSA).} Given a long code input and an NL description of a code unit, CUSA asks the model to extract the code unit that satisfies the description. The associated dataset is obtained from LongCodeU~\cite{li2025longcodeu}, a specialized long code understanding benchmark, whose inputs range from below 1K to above 64K tokens. To eliminate the influence of exceedingly long outputs, we only retain reference outputs with fewer than 256 tokens; thus, 257 valid instances remain, covering 81.59\% of the total. As such, we can deem CUSA as a contrast to the following task (i.e., RG) whose input and output are both long.
    \item \textbf{README Generation (RG).} Given the content of a complete code repository, RG requires the model to write its README document. This is another long code understanding task but simultaneously focusing on long outputs. We chose generate-readme-eval~\cite{patchedcodesreadme} as the evaluation dataset, which pairs 119 Python repositories with their human-written READMEs as references.
    \item \textbf{Repository-level Question Answering (RQA).} Given a question about a repository, RQA asks the model to produce an evidence-grounded answer, either directly or by exploring the repository as an agent.
To carry out this task, SWE-QA-Pro~\cite{cai2026sweqapro} was selected for experiments, which provides 260 questions from 26 long-tail Python repositories. For each repository, it contains 174.92 files, 36,984.81 lines of code, and 1,627.35 functions on average.
The questions are grouped into localization (where), factual (what), procedural (how), and causal (why) questions. This is also a long code understanding task, and answering these questions requires evidence distributed across repository files.
\end{itemize}

\begin{table*}[t]
\centering
\caption{Statistics of the data used for each studied task.}
\label{tab:task-statistics}
\footnotesize
\setlength{\tabcolsep}{2pt}
\renewcommand{\arraystretch}{1.12}

\begin{tabularx}{\textwidth}{@{}
>{\centering\arraybackslash}m{0.045\textwidth}
@{\hspace{10pt}}
>{\centering\arraybackslash}m{0.15\textwidth}
>{\centering\arraybackslash}p{0.08\textwidth}
@{\hspace{5pt}}
>{\centering\arraybackslash}p{0.055\textwidth}
YYYYYY
>{\centering\arraybackslash}p{0.13\textwidth}
@{}}

\toprule
& & & &
\multicolumn{3}{c}{\textbf{Input length}} &
\multicolumn{3}{c}{\textbf{Reference length}} &
\multirow{2}{*}{\shortstack{\textbf{Average}\\\textbf{edit rate (\%)}}}
\\

\cmidrule(lr){5-7}
\cmidrule(lr){8-10}

\textbf{Task} & \textbf{Benchmark} & \textbf{Language} & \textbf{\#Inst.} & \textbf{Mean} & \textbf{Med.} & \textbf{SD} & \textbf{Mean} & \textbf{Med.} & \textbf{SD} & \\
\midrule
\multirow{2}{*}{CS} & \multirow{2}{*}{CodeXGLUE} & Java & 400 & 175.46 & 91.50 & 295.88 & 24.52 & 12.50 & 54.49 & 34.1963 \\
& & Python & 400 & 257.07 & 157.50 & 368.64 & 17.09 & 11.00 & 25.45 & 36.0149 \\
\addlinespace[3pt]
\multirow{2}{*}{CMG} & \multirow{2}{*}{MCMDEval+} & Java & 400 & 554.04 & 366.00 & 465.19 & 15.32 & 14.00 & 7.30 & 25.1227 \\
& & Python & 400 & 455.21 & 361.00 & 310.56 & 13.24 & 12.00 & 4.68 & 30.2724 \\
\addlinespace[3pt]
CUSA & LongCodeU & Python & 257 & 24329.49 & 18546.00 & 19685.96 & 94.81 & 88.00 & 55.90 & -- \\
\addlinespace[3pt]
RG & \shortstack[c]{generate-readme-eval} & Python & 119 & 54079.66 & 56141.00 & 39045.96 & 6203.42 & 2765.00 & 8489.00 & 65.7570 \\
\midrule

\multicolumn{11}{@{}l}{\textbf{RQA: SWE-QA-Pro (Python, 260 instances)}} \\
\addlinespace[4pt]
\multicolumn{2}{c}{\textbf{\#Repos}} & \multicolumn{3}{c}{\textbf{Files (Mean / Med. / SD)}} & \multicolumn{3}{c}{\textbf{LOC (Mean / Med. / SD)}} & \multicolumn{3}{c}{\textbf{Functions (Mean / Med. / SD)}} \\
\cmidrule(lr){1-2}
\cmidrule(lr){3-5}
\cmidrule(lr){6-8}
\cmidrule(lr){9-11}
\multicolumn{2}{c}{26} & \multicolumn{3}{c}{174.92 / 80.00 / 223.10} & \multicolumn{3}{c}{36984.81 / 17472.00 / 46598.05} & \multicolumn{3}{c}{1627.35 / 935.50 / 2009.32} \\
\bottomrule
\end{tabularx}

\vspace{3pt}

\begin{minipage}{\textwidth}
\footnotesize
\raggedright

\textit{Notes.} To present benchmark statistics in a uniform standard, sample lengths (i.e., inputs and references) are measured in sub-tokens consistently using the DiffuCoder-7B-cpGRPO tokenizer, without added special tokens or truncation. Mean, Med., and SD denote the mean, median, and sample standard deviation, respectively. For each sample, we compute the unit-cost Levenshtein distance~\cite{levenshtein1966binary}
between the original and perturbed input sub-token ID sequences.
Following the input-length normalization used for word error rate~\cite{morris04_interspeech},
we divide this distance by the number of sub-tokens in the original input.
The final column reports the unweighted mean of these per-sample rates as a percentage. %
CUSA and RQA receive no additional perturbation, so their edit rates are not reported.

\end{minipage}
\end{table*}

To reduce the risk that studied AR LLMs and dLLMs have seen data points from selected benchmarks during their training, we follow previous studies~\cite{xue2025exploringliftingrobustnessllmpowered,9678706,YANG2025107699} and select six mainstream semantic-equivalent code transformation rules to automatically perturb code literals, thereby alleviating the data leakage problem.
Table~\ref{tab:perturbation-rules} summarizes these transformations, where every code sample was perturbed by all applicable rules.
It should be noted that benchmarks selected for CUSA and RQA were not perturbed in our experiments. The reason is, different from the CS and CMG tasks, CUSA and RQA are all long code question-answering problems, where their inputs and outputs are very hardly in pairs in both AR LLMs' and dLLMs' training bases. According to Yang et al. \cite{10.1145/3832279}, such a situation, even with data leakage, has very limited or even no influence on downstream assessment.

\begin{table}[t]
\centering
\caption{Six semantic-equivalent code transformation rules used in this work}
\label{tab:perturbation-rules}
\small
\setlength{\tabcolsep}{3pt}
\renewcommand{\arraystretch}{1.15}
\begin{tabularx}{\linewidth}{@{}>{\centering\arraybackslash}p{0.18\linewidth}>{\raggedright\arraybackslash}X p{0.30\linewidth}@{}}
\toprule
\textbf{Rule} & \textbf{Description} & \textbf{Example} \\
\midrule
AssignExpression & Replace a simple assignment with an equivalent compound assignment. & \texttt{x = x + y;} $\rightarrow$ \texttt{x += y;} \\
\addlinespace[4pt]
ConditionalExpression & Swap comparison operands and reverse the relational operator. & \texttt{a > 0} $\rightarrow$ \texttt{0 < a} \\
\addlinespace[4pt]
BinaryExpression & Rewrite a binary arithmetic expression into an equivalent form. & \texttt{a + b} $\rightarrow$ \texttt{a - (-b)} \\
\addlinespace[4pt]
AddingComments & Insert comments without changing executable statements. & \texttt{int x = 1;} $\rightarrow$ \texttt{int x = 1; // value} \\
\addlinespace[4pt]
VariableDeclaration & Move a declaration earlier in its block, preserving scope and initialization dependencies. & \texttt{\{ ... int x; \}} $\rightarrow$ \texttt{\{ int x; ... \}} \\
\addlinespace[4pt]
ForToWhileLoop & Convert a \texttt{for} loop to an equivalent \texttt{while} loop, preserving initialization, updates, and control flow. & \texttt{for(i=0;i<n;i++)\{s;\}} $\rightarrow$ \newline\texttt{i=0; while(i<n)\{s;i++;\}} \\
\bottomrule
\end{tabularx}
\end{table}

\subsection{Evaluation Metrics}\label{sec:evaluation-metrics}

Below, we introduce the evaluation metrics used in this work.

\noindent\textbf{BLEU~\cite{papineni2002bleu}.}
This metric measures local overlap between generated texts and their references, where $\hat{y}$ denotes a generated text and $y$ is its reference, $p_n$ is the modified precision of the $n$-grams in $\hat{y}$, $w_n = 1/4$, and the brevity penalty $\mathrm{BP}$ lowers the score of outputs shorter than the reference. It is used in RQ1-2 to evaluate the generation quality on the CS and CMG tasks as a precision-oriented metric.
\begin{equation}
  \mathrm{BLEU} = \mathrm{BP} \cdot \exp\Big(\sum_{n=1}^{4} w_n \log p_n\Big), \qquad
  \mathrm{BP} = \min\big(1,\; e^{\,1 - |y|/|\hat{y}|}\big),
  \label{eq:bleu}
\end{equation}

\noindent\textbf{ROUGE-L~\cite{lin2004rouge}.}
It is a recall-oriented similarity metric whose computation is based on the Longest Common Subsequence (LCS) of the candidate and reference texts. Because LCS matches need not be contiguous, ROUGE-L preserves relative token order and emphasizes sequence-level coverage, complementing BLEU’s focus on local precision. Among its hyperparameters, we fix $\beta$=1 to obtain a balanced recall-oriented analysis. ROUGE-L is also used in RQ1-2 to evaluate the generation quality on the CS and CMG tasks.
\begin{equation}
  R_{\mathrm{lcs}} = \frac{\mathrm{LCS}(\hat{y}, y)}{|y|}, \qquad
  P_{\mathrm{lcs}} = \frac{\mathrm{LCS}(\hat{y}, y)}{|\hat{y}|}, \qquad
  \text{ROUGE-L} = \frac{(1+\beta^2)\, R_{\mathrm{lcs}} P_{\mathrm{lcs}}}{R_{\mathrm{lcs}} + \beta^2 P_{\mathrm{lcs}}}.
  \label{eq:rouge}
\end{equation}

\noindent\textbf{FLOPs.} To assess computational cost in RQ3, we estimate FLOPs per sample from each model's architecture and decoding schedule. Kim et al.~\cite{kim2025beyond} analyze linear and attention costs across autoregressive, full-sequence diffusion, and block-wise diffusion decoding, explicitly considering repeated denoising and KV-cache reuse. Following this decomposition, we compute:
\begin{equation}
  \mathrm{FLOPs} \approx \sum_{k=1}^{K} \left(C_{\mathrm{linear}}q_k + C_{\mathrm{attn}}q_k c_k\right),
  \label{eq:flops}
\end{equation}
where $K$ is the number of forward passes in the assumed decoding schedule, $q_k$ is the number of positions processed in pass $k$, and $c_k$ is the corresponding key--value sequence length. The architecture-specific coefficients account for linear transformations, including feed-forward and vocabulary projections, and attention matrix multiplications, respectively. We count a multiplication and an addition as two FLOPs. The schedules include prompt processing, distinguish AR decoding with and without KV caching, assume full-canvas forwards for LLaDA, and use output-aware block-cached decoding with a cache-update pass per completed block for Stable-DiffCoder-8B-Instruct. We report mean theoretical TFLOPs per sample.

\noindent\textbf{Throughput \cite{li2026exploring}.} To assess time efficiency in RQ3, decoding throughput is measured as:
\begin{equation}
  \mathrm{Throughput}
  = \frac{1}{N}\sum_{i=1}^{N}\frac{G_i}{T_i}
  \quad \text{(tokens/s)},
  \label{eq:throughput}
\end{equation}
where $N$ is the number of evaluated samples, $G_i$ is the number of generated tokens for sample $i$, and $T_i$ is its decoding time, measured as the wall-clock time from the first decoding call until generation is complete.

For README generation in RQ4, BLEU and ROUGE-L are computed against the reference README. In addition, the automated evaluation script provided with generate-readme-eval~\cite{patchedcodesreadmeeval} is used for a multi-dimensional, fine-grained assessment of README quality, and four of its dimensions are reported: structural similarity, keyword coverage, code consistency, and readability. These dimensions assess different properties of a README rather than a single combined quality score.

\noindent\textbf{Structural Similarity.} The script splits each README into sections at Markdown headings and compares the generated README with the reference in two respects:
\begin{equation}
\mathrm{StructuralSimilarity}
= \frac{1}{2}\,\mathrm{SectionSimilarity}
+ \frac{1}{2}\,\mathrm{TitleSimilarity},
\label{eq:ss}
\end{equation}
\begin{equation}
  \mathrm{SectionSimilarity} = 1 - \frac{|n_y - n_{\hat{y}}|}{\max(n_y, n_{\hat{y}})}, \qquad
  \mathrm{TitleSimilarity} = \frac{|H_y \cap H_{\hat{y}}|}{\max(|H_y|, |H_{\hat{y}}|)},
  \label{eq:ss-parts}
\end{equation}

where $n_y$ and $n_{\hat{y}}$ are the numbers of sections and $H_y$ and $H_{\hat{y}}$ the sets of section titles of the reference and the generated README. SectionSimilarity compares the number of sections, and TitleSimilarity measures the overlap of section titles.

\noindent\textbf{Keyword Coverage.}
This metric checks whether the generated README mentions the keywords of five topics: $\mathcal{K} = \{$installation, usage, API, example, license$\}$. If a keyword occurs in $\hat{y}$, it counts as 1 point, and each keyword contributes equally to the total KeywordCoverage score.
\begin{equation}
  \mathrm{KeywordCoverage} = \frac{1}{|\mathcal{K}|}\sum_{k \in \mathcal{K}} \mathbb{1}\big[k \text{ occurs in } \hat{y}\big],
  \label{eq:ir}
\end{equation}

\noindent\textbf{Code Consistency.} This metric measures how well the README is grounded in the actual code, as the proportion of the functions and classes defined in the repository that are mentioned in the generated README:
\begin{equation}
  \mathrm{CodeConsistency} = \frac{|E_{hit}|}{|E|},
  \label{eq:cc}
\end{equation}
where $E$ is the set of function and class names extracted from the \texttt{def} and \texttt{class} statements of the repository, and $E_{hit}$ is the number of elements of $E$ that are mentioned in the generated README.

\noindent\textbf{Readability.} This metric is adapted from Flesch Reading Ease Score (FRES)~\cite{flesch1948readability}, where $\#\text{words}$ and $\#\text{sentences}$ denotes the total number of words and sentences in the generated README; $\#\text{syllables}$ represents the total number of syllables. As such, $\frac{\#\text{words}}{\#\text{sentences}}$ denotes the average sentence length, while $\frac{\#\text{syllables}}{\#\text{words}}$ stands for the average syllables per word. As such, FRES means that the longer the sentences and the more syllables the words have, the more complex the text is. Therefore, higher FRES indicate text that is easier to read.
\begin{equation}
  \mathrm{FRES} = 206.835 - 1.015\,\frac{\#\text{words}}{\#\text{sentences}} - 84.6\,\frac{\#\text{syllables}}{\#\text{words}}, \qquad
  \mathrm{Readability} = \frac{\mathrm{FRES}}{100}.
  \label{eq:rd}
\end{equation}

\noindent\textbf{SWE-QA-Pro Evaluation \cite{cai2026sweqapro}.}
For RQ5, we follow the evaluation metrics used in SWE-QA-Pro to measure the answering quality towards repository-level questions. Specifically, it uses GPT-5~\cite{openai_gpt5} as a judge to rate each automatically generated answer along five dimensions $\mathcal{D}$:  (1) correctness, indicating the consistency of factual and technical statements with the repository, (2) completeness, measuring the coverage of the requested key information, (3) relevance, assessing whether the answer staying focused on the question, (4) clarity, showing the organization and understandability, and (5) reasoning quality, demonstrating a coherent process supported by repository evidence. Each dimension is scored on an integer scale from 1 to 10, each answer is judged three times to obtain a stable measurement. As such, given a question $q$, its final score can be computed as below, where $s_{d,k}^{q}$ is the score of the $k$-th judgment towards dimension $d$ for this question $q$.
\begin{equation}
  \mathrm{Score}(q) = \sum_{d \in \mathcal{D}} \frac{1}{3}\sum_{k=1}^{3} s_{d,k}^{q},
  \label{eq:sweqa}
\end{equation}

\subsection{Implementation}\label{sec:implementation}

In our experiments, closed-source models are accessed through their official APIs. Open-source models are loaded from their official Hugging Face repositories, and inference is executed locally. Each is deployed on a single NVIDIA GeForce RTX 4090 GPU with 24\,GB of GDDR6X memory~\cite{nvidia2022rtx4090}.
During the inference, we disable extended thinking or use instant mode to reduce the influence of additional reasoning on the comparison.
Each configuration with a nonzero temperature is evaluated over three independent runs, and the reported results are averaged across these runs.

Following each task and associated benchmarks' original setting, RQ1–RQ3 use one-shot prompting: each prompt includes the task instruction, one worked input–output example, and one instance for the model to answer. RQ4 and RQ5 use the prompt templates provided by their respective benchmarks. The complete prompt templates used in our experiments are available in our open-source repository. All AR LLMs and dLLMs are compared with a consistent setting in each RQ.

\section{Study Results}\label{sec:study-results}

\subsection{RQ1: Effectiveness of dLLMs on Code Comprehension}\label{sec:rq1-effectiveness-on-code-comprehension}

\noindent\textbf{Setting.} RQ1 evaluates nine dLLMs and seven AR LLMs on CS and CMG in Java and Python, using BLEU and ROUGE-L to measure generation quality. Details of the models, tasks, and evaluation metrics are provided in Section \ref{sec:study-design}.
We use the results of varying one inference parameter at a time in RQ2 (Section~\ref{sec:rq2-impact-of-inference-settings}) to guide configuration selection for each dLLM and task. To select a common setting for Java and Python, we first average each metric across the two languages with equal weights. For each model and task, we independently apply min--max normalization to the mean BLEU and ROUGE-L scores across all eligible configurations, including the reference configuration. We then compute a composite score for each configuration by taking the arithmetic mean of the two normalized scores. For each inference parameter, we select the value that achieves the highest composite score in the corresponding single-parameter sweep. Table~\ref{tab:optimal-parameters} reports the configurations used in RQ1, including exceptions to the shared settings. For AR LLMs, we set the temperature to zero for single-response evaluation~\cite{ullah2024llms,song2025good,10.1145/3697010}.

\noindent\textbf{Sensitivity to language-specific selection.}
Using a common setting limits the influence of language-specific tuning on the comparison between Java and Python. We therefore repeated the selection separately for each language using the same single-parameter candidates. The shared and language-specific selections agreed in 27 of 36 model--task--language comparisons. In 30 of 36 comparisons, neither BLEU nor ROUGE-L was more than 1\% lower under the shared selection than under separate selection. Five of the eight model rankings (two tasks, two languages, and two metrics) were unchanged. These results suggest that sharing configurations has a limited impact on the observed performance and model rankings among the evaluated candidates.

\noindent\textbf{Results and Analyses.}
The results are summarized in Table~\ref{tab:rq1-effectiveness}.

\begin{table*}[t]
\centering
\caption{Effectiveness comparison of AR LLMs and dLLMs on code summarization and commit message generation.}
\label{tab:rq1-effectiveness}
\label{fig:rq1-commit}
\label{fig:rq1-codesum}
\footnotesize
\setlength{\tabcolsep}{3pt}
\renewcommand{\arraystretch}{1.25}
\newcommand{\rqOneMean}[2]{\cellcolor[HTML]{#1}$#2$}
\newcommand{\rqOneStat}[3]{\cellcolor[HTML]{#1}$#2$\,{\scriptsize $\pm #3$}}
\resizebox{\textwidth}{!}{%
\begin{tabular}{@{}ccl*{8}{>{\raggedright\arraybackslash\hspace*{3pt}}p{1.35cm}}@{}}
\toprule
& & & \multicolumn{4}{c}{Code summarization} & \multicolumn{4}{c}{Commit message generation} \\
\cmidrule(lr){4-7}\cmidrule(lr){8-11}
& & & \multicolumn{2}{c}{Java} & \multicolumn{2}{c}{Python} & \multicolumn{2}{c}{Java} & \multicolumn{2}{c}{Python} \\
\cmidrule(lr){4-5}\cmidrule(lr){6-7}\cmidrule(lr){8-9}\cmidrule(lr){10-11}
Type & Domain & Model & \multicolumn{1}{c}{BLEU (\%)} & \multicolumn{1}{c}{ROUGE-L (\%)} & \multicolumn{1}{c}{BLEU (\%)} & \multicolumn{1}{c}{ROUGE-L (\%)} & \multicolumn{1}{c}{BLEU (\%)} & \multicolumn{1}{c}{ROUGE-L (\%)} & \multicolumn{1}{c}{BLEU (\%)} & \multicolumn{1}{c}{ROUGE-L (\%)} \\
\midrule
\multirow{9}{*}{dLLM} & \multirow{4}{*}{General} & LLaDA-8B-Instruct & \rqOneMean{90BEE0}{22.70} & \rqOneMean{A5CAE6}{21.83} & \rqOneMean{A2C8E5}{24.52} & \rqOneMean{B8D5EB}{22.55} & \rqOneStat{A8CCE7}{25.14}{0.44} & \rqOneStat{B7D4EB}{13.97}{0.53} & \rqOneStat{C5DCEF}{20.30}{0.47} & \rqOneStat{CFE2F2}{10.54}{0.51} \\
& & LLaDA-1.5 & \rqOneStat{91BEE0}{22.64}{0.36} & \rqOneStat{A8CCE7}{21.39}{0.56} & \rqOneStat{9FC6E4}{25.03}{0.32} & \rqOneStat{BCD7EC}{21.93}{0.19} & \rqOneStat{A9CCE7}{25.03}{0.26} & \rqOneStat{B6D4EB}{14.14}{0.06} & \rqOneStat{C3DBEE}{20.78}{0.62} & \rqOneStat{CDE1F1}{10.82}{0.73} \\
& & Dream-v0-Instruct-7B & \rqOneStat{94C0E1}{22.31}{0.00} & \rqOneStat{87B8DE}{25.88}{0.01} & \rqOneStat{85B7DD}{\mathbf{28.93}}{0.04} & \rqOneStat{8DBCDF}{29.99}{0.06} & \rqOneStat{9FC6E4}{27.91}{0.15} & \rqOneStat{9AC3E3}{19.23}{0.05} & \rqOneStat{B1D1E9}{24.93}{0.20} & \rqOneStat{AACDE8}{15.67}{0.02} \\
& & Mercury 2 & \rqOneStat{9AC3E3}{21.59}{0.00} & \rqOneStat{C0D9EE}{18.20}{0.38} & \rqOneStat{ADCEE8}{22.99}{0.36} & \rqOneStat{CADFF1}{19.37}{0.30} & \rqOneStat{9EC5E4}{28.27}{0.11} & \rqOneStat{AACDE7}{16.36}{0.06} & \rqOneStat{A9CCE7}{26.76}{0.13} & \rqOneStat{B4D2EA}{14.32}{0.19} \\
\cmidrule(l){2-11}
& \multirow{5}{*}{Coder} & Stable-DiffCoder-8B-Instruct & \rqOneStat{F6F9FD}{11.27}{0.26} & \rqOneStat{F2F7FC}{11.36}{0.38} & \rqOneStat{F6F9FD}{11.96}{0.31} & \rqOneStat{F3F7FC}{12.25}{0.05} & \rqOneMean{98C2E2}{30.01} & \rqOneMean{A4C9E6}{17.43} & \rqOneMean{B9D5EC}{23.07} & \rqOneMean{C8DEF0}{11.49} \\
& & Dream-Coder-v0-Instruct-7B & \rqOneStat{E2EEF7}{13.47}{0.12} & \rqOneStat{EAF2FA}{12.38}{0.16} & \rqOneStat{E7F0F9}{14.18}{0.24} & \rqOneStat{EDF4FB}{13.30}{0.42} & \rqOneStat{BAD6EC}{19.84}{0.28} & \rqOneStat{C5DCEF}{11.38}{0.24} & \rqOneStat{D5E6F4}{16.56}{0.51} & \rqOneStat{D6E7F4}{9.46}{0.25} \\
& & DiffuCoder-7B-cpGRPO & \rqOneMean{8DBCDF}{23.02} & \rqOneMean{94C0E1}{24.18} & \rqOneMean{8BBADF}{28.06} & \rqOneMean{A6CAE6}{25.71} & \rqOneStat{98C2E2}{29.85}{0.28} & \rqOneStat{A2C8E5}{17.83}{0.23} & \rqOneStat{9EC6E4}{29.26}{0.27} & \rqOneStat{A6CAE6}{16.26}{0.12} \\
& & DreamOn-v0-7B & \rqOneStat{A4C9E6}{20.43}{1.81} & \rqOneStat{85B7DD}{\mathbf{26.21}}{0.48} & \rqOneStat{8EBCDF}{27.62}{0.01} & \rqOneStat{85B7DD}{\mathbf{31.43}}{0.05} & \rqOneStat{B1D1EA}{22.46}{0.17} & \rqOneStat{A9CCE7}{16.55}{0.27} & \rqOneStat{C9DFF0}{19.25}{0.01} & \rqOneStat{AFCFE9}{15.05}{0.05} \\
& & Mercury Edit 2 & \rqOneStat{89B9DE}{23.52}{0.12} & \rqOneStat{A7CBE7}{21.61}{0.13} & \rqOneStat{95C0E1}{26.57}{0.12} & \rqOneStat{B2D1EA}{23.62}{0.09} & \rqOneStat{93BFE1}{31.45}{0.09} & \rqOneStat{8DBCDF}{21.71}{0.23} & \rqOneStat{98C2E2}{30.69}{0.04} & \rqOneStat{85B7DD}{\mathbf{20.93}}{0.09} \\
\midrule
\multirow{7}{*}{AR LLM} & \multirow{4}{*}{General} & Llama-2-7b-chat-hf & \rqOneMean{E0ECF7}{13.73} & \rqOneMean{E8F1F9}{12.64} & \rqOneMean{DFECF7}{15.35} & \rqOneMean{E6F0F9}{14.48} & \rqOneMean{D0E3F2}{13.41} & \rqOneMean{E0ECF7}{6.34} & \rqOneMean{D7E7F4}{15.95} & \rqOneMean{E3EEF8}{7.68} \\
& & DeepSeek-R1-Distill-Llama-8B & \rqOneMean{D8E7F5}{14.64} & \rqOneMean{E5EFF8}{13.17} & \rqOneMean{DCEAF6}{15.86} & \rqOneMean{EBF3FA}{13.70} & \rqOneMean{F6F9FD}{2.11} & \rqOneMean{F6F9FD}{2.30} & \rqOneMean{F1F6FC}{9.88} & \rqOneMean{ECF3FA}{6.40} \\
& & Qwen3-8B & \rqOneMean{C5DCEF}{16.81} & \rqOneMean{DFECF7}{13.87} & \rqOneMean{AECFE9}{22.70} & \rqOneMean{CDE1F1}{18.97} & \rqOneMean{A2C8E5}{26.90} & \rqOneMean{B1D1E9}{15.07} & \rqOneMean{C8DEF0}{19.43} & \rqOneMean{CEE2F2}{10.64} \\
& & Claude Sonnet 4.5 & \rqOneMean{85B7DD}{\mathbf{23.95}} & \rqOneMean{A5CAE6}{21.87} & \rqOneMean{8BBADF}{28.09} & \rqOneMean{A8CCE7}{25.27} & \rqOneMean{85B7DD}{\mathbf{35.59}} & \rqOneMean{85B7DD}{\mathbf{23.16}} & \rqOneMean{85B7DD}{\mathbf{35.09}} & \rqOneMean{8CBBDF}{19.96} \\
\cmidrule(l){2-11}
& \multirow{3}{*}{Coder} & CodeLlama-7b-Instruct-hf & \rqOneMean{90BDE0}{22.77} & \rqOneMean{A4C9E6}{21.92} & \rqOneMean{C9DFF0}{18.75} & \rqOneMean{D2E4F3}{18.12} & \rqOneMean{EBF3FA}{5.23} & \rqOneMean{EAF2FA}{4.51} & \rqOneMean{F6F9FD}{8.80} & \rqOneMean{F6F9FD}{5.02} \\
& & deepseek-coder-6.7b-instruct & \rqOneMean{CDE1F2}{15.82} & \rqOneMean{D4E5F3}{15.39} & \rqOneMean{DAE8F5}{16.24} & \rqOneMean{DCEAF6}{16.26} & \rqOneMean{ADCFE8}{23.65} & \rqOneMean{C2DAEE}{11.98} & \rqOneMean{F1F6FC}{9.86} & \rqOneMean{E3EEF8}{7.67} \\
& & Qwen2.5-Coder-7B-Instruct & \rqOneMean{DFEBF6}{13.89} & \rqOneMean{F6F9FD}{10.79} & \rqOneMean{E0ECF7}{15.26} & \rqOneMean{F6F9FD}{11.78} & \rqOneMean{A6CAE6}{25.96} & \rqOneMean{BAD6EC}{13.36} & \rqOneMean{D1E3F2}{17.51} & \rqOneMean{CEE2F2}{10.64} \\
\bottomrule
\end{tabular}%
}
\smallskip
\begin{minipage}{\textwidth}
\scriptsize
\textit{Notes.} Scores are means by language. Where multiple runs are available, scores are shown as mean $\pm$ sample standard deviation across runs. Bold denotes the highest mean in each metric column.
\end{minipage}
\end{table*}

\begin{table*}[t]
\centering
\caption{Task-specific inference configurations evaluated in RQ1.}\label{tab:optimal-parameters}
\footnotesize
\renewcommand{\multirowsetup}{\centering}
\begin{tabularx}{\textwidth}{
  >{\raggedright\arraybackslash\hsize=0.8\hsize}X
  >{\raggedright\arraybackslash\hsize=1.8\hsize}X
  >{\centering\arraybackslash\hsize=0.6\hsize}X
  >{\centering\arraybackslash\hsize=0.6\hsize}X
  >{\centering\arraybackslash\hsize=0.6\hsize}X
  >{\centering\arraybackslash\hsize=0.6\hsize}X
  >{\centering\arraybackslash\hsize=0.6\hsize}X
}
\toprule
\textbf{Task} & \textbf{Model} & \textbf{$L$} & \textbf{$S$} & \textbf{$R$} & \textbf{$\tau$} & \textbf{$B$} \\
\midrule
\multirow{9}{*}{CMG}
 & DiffuCoder-\allowbreak{}7B-\allowbreak{}cpGRPO & 256 & 256 & entropy & 0.30 & 16 \\
 & Dream-\allowbreak{}Coder-\allowbreak{}v0-\allowbreak{}Instruct-\allowbreak{}7B & 1024 & 128 & random & 1.20 & 1 \\
 & Dream-\allowbreak{}v0-\allowbreak{}Instruct-\allowbreak{}7B & 256 & 512 & entropy & 0.10 & 1 \\
 & DreamOn-\allowbreak{}v0-\allowbreak{}7B & 256 & 128, 256 & entropy & 0.10 & 1 \\
 & LLaDA-\allowbreak{}1.5 & 256 & 256 & random & 0.80 & 128 \\
 & LLaDA-\allowbreak{}8B-\allowbreak{}Instruct & 256 & 256 & random & 0.80 & 128 \\
 & Stable-\allowbreak{}DiffCoder-\allowbreak{}8B-\allowbreak{}Instruct & 64 & 128 & entropy & 0.00 & 2 \\
 & Mercury 2 & 64 & - & - & 0.80 & - \\
 & Mercury Edit 2 & 64 & - & - & 0.30 & - \\
\midrule
\multirow{9}{*}{CS}
 & DiffuCoder-\allowbreak{}7B-\allowbreak{}cpGRPO & 256 & 256 & random & 0.00 & 1 \\
 & Dream-\allowbreak{}Coder-\allowbreak{}v0-\allowbreak{}Instruct-\allowbreak{}7B & 64 & 64 & random & 0.80 & 1 \\
 & Dream-\allowbreak{}v0-\allowbreak{}Instruct-\allowbreak{}7B & 256 & 64 & entropy & 0.20 & 1 \\
 & DreamOn-\allowbreak{}v0-\allowbreak{}7B & 256 & 128 & entropy & 0.10 & 1 \\
 & LLaDA-\allowbreak{}1.5 & 1024 & 64 & random & 0.10 & 128 \\
 & LLaDA-\allowbreak{}8B-\allowbreak{}Instruct & 1024 & 64 & random & 0.00 & 128 \\
 & Stable-\allowbreak{}DiffCoder-\allowbreak{}8B-\allowbreak{}Instruct & 64 & 64 & random & 0.80 & 64 \\
 & Mercury 2 & 64 & - & - & 0.90 & - \\
 & Mercury Edit 2 & 256 & - & - & 0.20 & - \\
\bottomrule
\end{tabularx}
\end{table*}

\textbf{(1) Overall performance advantages of dLLMs do not imply uniformly better individual models.}
Across the evaluated models, dLLMs achieve higher mean BLEU and ROUGE-L scores than AR LLMs on both tasks. For CS, the scores are 21.71 and 21.29 for dLLMs, compared with 18.13 and 16.30 for AR LLMs; for CMG, the corresponding scores are 25.09 and 15.17 versus 17.81 and 10.34.However, Claude Sonnet 4.5, an AR LLM, ranks first in four of the eight comparisons in Table~\ref{tab:rq1-effectiveness}. On CS, it achieves the highest BLEU score on Java. On CMG, it leads in both metrics on Java and in BLEU on Python.
Among the closed-weight dLLMs, Mercury Edit 2 comes closest to Claude Sonnet 4.5 on CMG, with a small gap in average ROUGE-L (21.32 versus 21.56) but a larger gap in average BLEU (31.07 versus 35.34).

\textbf{(2) Given comparable parameter scales, open-weight dLLMs dominate both tasks overall.}
On CS, CodeLlama-7b-Instruct-hf leads the open-weight AR models with average BLEU and ROUGE-L scores across Java and Python of 20.76 and 20.02, respectively; five of the seven open-weight dLLMs outperform this model on both metrics. On CMG, Qwen3-8B leads the open-weight AR models with average BLEU and ROUGE-L scores across Java and Python of 23.16 and 12.86, respectively; three of the seven open-weight dLLMs outperform this model on both metrics. These results show that, given comparable scales, multiple open-weight dLLMs are competitive with leading open-weight AR models, although their advantages vary by task.

\textbf{(3) Between Python and Java, dLLMs' superiority is more prominent in the former.}
For code summarization, dLLMs outperform AR LLMs by 23.4\% in BLEU and 31.3\% in ROUGE-L on Python, compared with 15.7\% and 29.9\% on Java. For commit message generation, the corresponding gains are 41.2\% and 42.4\% on Python, versus 40.5\% and 50.6\% on Java. The cross-language difference is more pronounced for BLEU on CS and for ROUGE-L on CMG.

All nine dLLMs perform better on Python for code summarization across both metrics. DreamOn-v0-7B, for example, gains 7.19 BLEU and 5.22 ROUGE-L points, possibly benefiting from fine-tuning on approximately 110K Python instruction--solution pairs~\cite{wu2026dreamon}. Conversely, all nine dLLMs perform better on Java for commit message generation. Their larger relative BLEU advantage on Python primarily reflects weaker AR baselines. Excluding deepseek-coder-6.7b-instruct, whose BLEU drops from 23.65 to 9.86, reverses the cross-language gap in relative BLEU gains from 0.73 percentage points in favor of Python to 14.27 percentage points in favor of Java.

Consistent with Li et al.~\cite{li2026exploring}, who attribute much of the cross-language performance gap in code generation to a subset of models, our results show that language preferences also vary across code comprehension tasks.

\textbf{(4) dLLMs' relative advantage is larger in understanding dynamic code changes than static code snippets.}
Relative to the AR LLMs, dLLMs achieve average BLEU and ROUGE-L gains of 19.7\% and 30.6\% on the CS task, compared with 40.8\% and 46.8\% on the CMG task. The two tasks place different demands on code comprehension. While CS summarizes the functionality of a given code snippet, CMG additionally requires comparing code before and after a modification and identifying the relevant changes. Prior work highlights the value of jointly representing code context and differences between versions for CMG~\cite{xu2022combining,jiang2024commit}.
One possible explanation is that bidirectional attention in masked diffusion models helps relate relevant elements in the code before and after a change, while iterative denoising can refine low-confidence token predictions as the generated context develops. Together, these mechanisms may support understanding the modification and generating a description that distinguishes the changes from the surrounding unchanged functionality.

\textbf{(5) A larger training base may not induce higher code comprehension performance.}
DiffuCoder-7B-cpGRPO and Dream-Coder-v0-Instruct-7B both originate from Qwen2.5-Coder-7B~\cite{gong2025diffucoder,xie2025dreamcoder}, but the former consistently surpasses the latter across both tasks, PLs, and metrics. For code summarization, its BLEU lead is 9.55 points on Java and 13.88 on Python, and its ROUGE-L lead is 11.81 and 12.41 points, respectively. For commit message generation, the corresponding margins are 10.01 and 12.70 points for BLEU and 6.45 and 6.80 points for ROUGE-L.
Even more surprisingly, DiffuCoder-7B-cpGRPO uses fewer pretraining tokens (130B versus 322B) and SFT examples (436K versus 5M). One possible contributor is training-stage design. DiffuCoder combines early-stopped adaptation with mid-training on less noisy data and OpenCoder SFT, whereas Dream-Coder uses context-adaptive noise rescheduling and Ling-Coder-SFT~\cite{gong2025diffucoder,xie2025dreamcoder}.
DiffuCoder's original study reports that extending adaptation pretraining reduced downstream validation performance~\cite{gong2025diffucoder}, suggesting that allocating training to selected data may be more effective than simply increasing its volume.
Although Dream-Coder's execution-based reinforcement learning rewards code correctness, it does not directly optimize natural-language descriptions of code or changes~\cite{xie2025dreamcoder}. Indeed, Dream-Coder outperforms DiffuCoder-cpGRPO on several code generation benchmarks in its original report, but this superiority does not transfer to code comprehension tasks.

\textbf{(6) The advantage of code specialization depends on the task and model family.}
For CS, the four general-purpose dLLMs outperform the five code-specialized dLLMs on average in both BLEU (23.84 versus 20.01) and ROUGE-L (22.64 versus 20.21). For CMG, the code-specialized models have higher means in both BLEU (25.25 versus 24.89) and ROUGE-L (15.81 versus 14.38). Within families, Mercury Edit 2 outperforms Mercury 2 on both metrics for both tasks, whereas Dream-Coder-v0-Instruct-7B trails Dream-v0-Instruct-7B throughout.

\begin{answerbox} \textbf{Answer to RQ1:} The evaluated dLLMs achieve higher mean BLEU and ROUGE-L than the AR LLMs on both CS and CMG in Java and Python. Their relative advantage is larger on CMG. The leading model varies by task and metric, and code specialization alone does not predict which model performs best.
\end{answerbox}

\subsection{RQ2: Impact of Inference Settings on Effectiveness}\label{sec:rq2-impact-of-inference-settings}

\noindent\textbf{Setting.} We evaluate the nine dLLMs on the same CS and CMG datasets as in RQ1. In experiments, we vary one supported hyperparameter at a time while holding the remaining parameters fixed, thereby exploring their influence individually. To make dLLMs comparable when tuning hyperparameters, we adopt the same reference settings for dLLMs wherever supported across both tasks.
According to most dLLMs' default settings, the reference generation limit is 256 tokens. Where supported, we use entropy-based remasking and 256 diffusion steps. The reference block length is 16 for the two LLaDA models, DiffuCoder-7B-cpGRPO, and Stable-DiffCoder-8B-Instruct, and 1 for the three Dream models. The reference temperature is 0.1 except for Mercury 2, which uses 0.75.

DreamOn-v0-7B uses 128 steps for CS and for CMG in Python. For CMG in Java, each generation limit has one run at 128 steps and two at 256 steps. We average the three runs at each limit. The temperature experiment uses 256 steps. Table~\ref{tab:remasking-comparison} reports the separate comparison of remasking strategies under matched settings.

For generation length, diffusion steps, and block length, we use a subset of the values evaluated by Li et al.~\cite{li2026exploring}. As in their study, we double each parameter successively to cover a wide range of values with relatively few settings. Specifically, we consider $L \in \{64,128,256,512,1024\}$, $S \in \{16,32,64,128,256,512\}$, and $B \in \{1,2,4,8,16,32,64,128\}$.

For temperature, we extend the values tested by Li et al.~\cite{li2026exploring} by adding $0.1$ and $0.3$ to examine smaller changes at low temperatures. Thus, we evaluate $\tau \in \{0,0.1,0.2,0.3,0.4,0.8,1.2,1.6,2.0\}$. For Mercury 2, we evaluate $\tau \in \{0.5,0.6,0.7,0.75,0.8,0.9,1.0\}$ to cover the range supported by its API and include its default temperature of $0.75$.\footnote{\url{https://docs.inceptionlabs.ai/api-reference/chat/create-a-chat-completion}}

For remasking, we compare entropy-based remasking~\cite{gong2025diffucoder} with random remasking to examine whether selecting positions based on prediction uncertainty improves performance. For models whose released implementations provide only low-confidence remasking, we additionally implement entropy-based remasking.

\begin{figure*}[tbp]
\centering
\includegraphics[width=\linewidth]{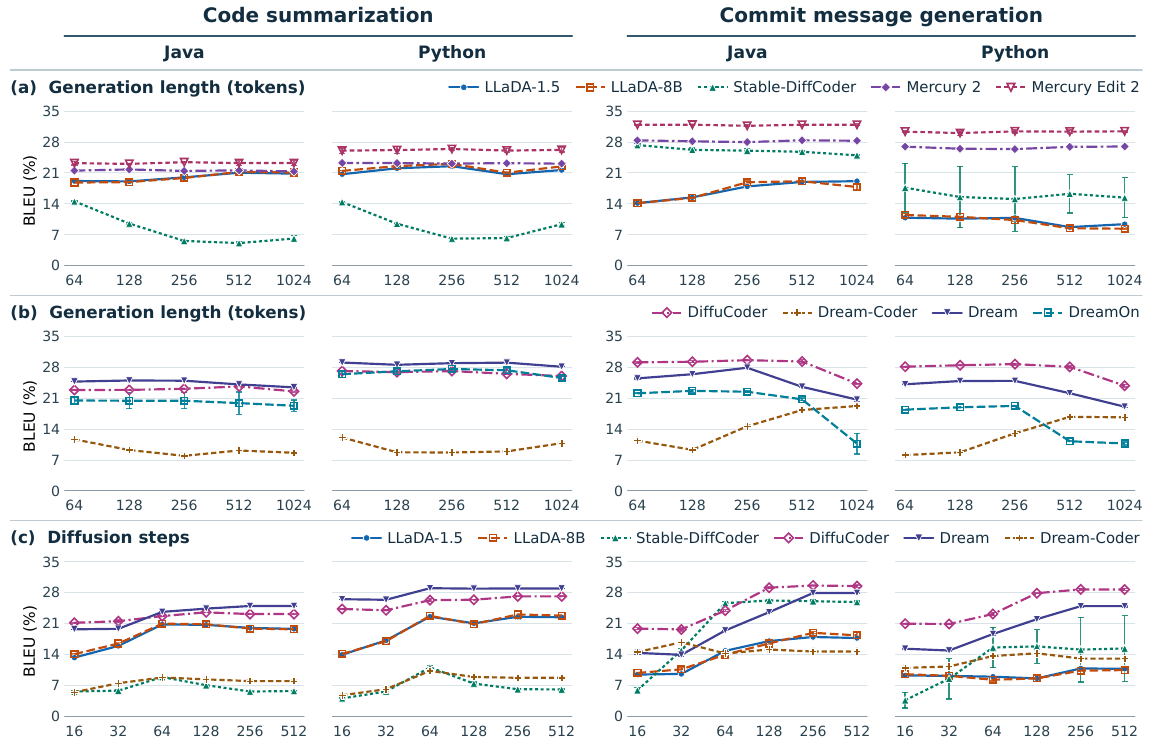}
\caption{Hyperparameter analysis of dLLMs on code summarization and commit message generation in terms of BLEU. Panels (a) and (b) show the impact of maximum generation length ($L$), while panel (c) shows the impact of the number of diffusion steps ($S$). Error bars represent one standard deviation across runs where available.}
\label{fig:rq3-length-steps-bleu}
\Description{Across Java and Python, the BLEU scores of Stable-DiffCoder on code summarization fall sharply as the length increases from 64 to 256 tokens. The two Mercury models vary little with length.}
\end{figure*}

\begin{figure*}[tbp]
\centering
\includegraphics[width=\linewidth]{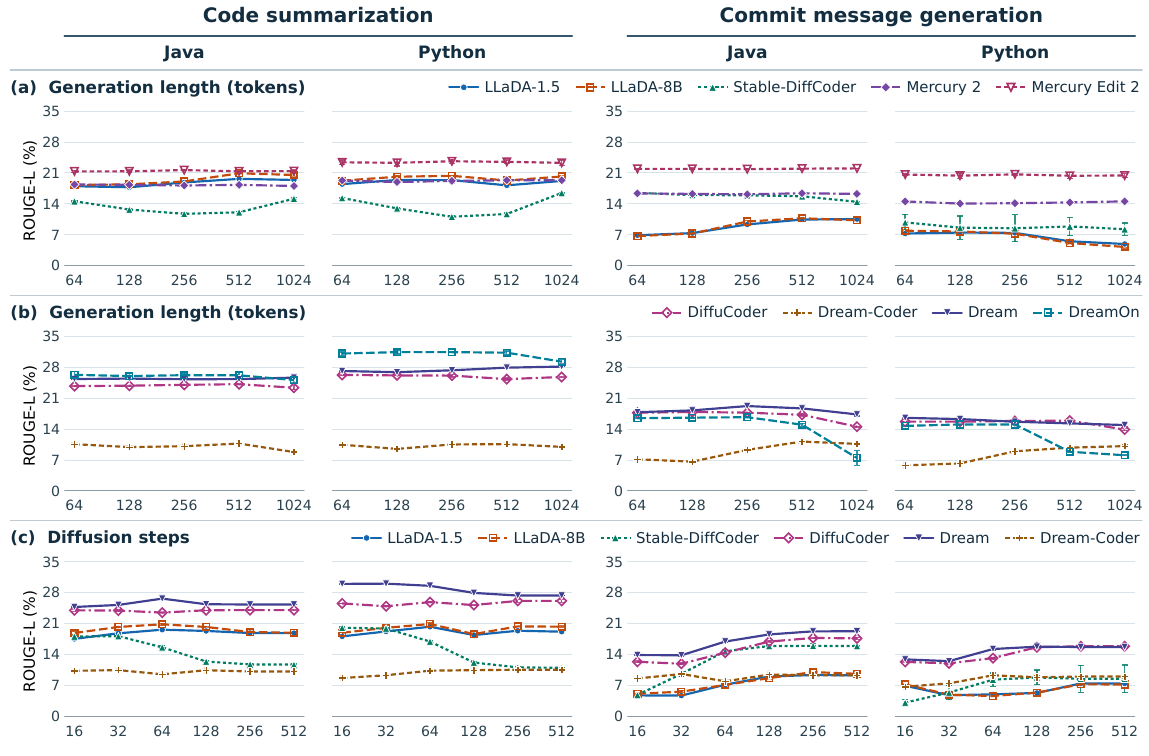}
\caption{Hyperparameter analysis of dLLMs on code summarization and commit message generation in terms of ROUGE-L. Panels (a) and (b) show the impact of maximum generation length ($L$), while panel (c) shows the impact of the number of diffusion steps ($S$). Error bars represent one standard deviation across runs where available.}
\label{fig:rq3-length-steps-rouge}
\Description{For both LLaDA models, the highest observed ROUGE-L scores occur at 64 steps for code summarization and 256 steps for commit message generation in both languages.}
\end{figure*}

\noindent\textbf{Results and Analyses.} Figures~\ref{fig:rq3-length-steps-bleu} and~\ref{fig:rq3-length-steps-rouge} show how the maximum generation length and the number of diffusion steps affect BLEU and ROUGE-L, respectively.

\textbf{(1) A higher generation limit does not consistently improve either task.}
For each task, we compare $L=64$ with $L=1024$ for each of the nine dLLMs separately on Java and Python (Figures~\ref{fig:rq3-length-steps-bleu} and~\ref{fig:rq3-length-steps-rouge}). Both BLEU and ROUGE-L increase in five of the 18 comparisons for CS and in five of the 18 for CMG. Both decrease in seven comparisons for CS and eleven for CMG. For example, on CS, increasing $L$ from 64 to 256 lowers BLEU for Stable-DiffCoder-8B-Instruct from 14.55 to 5.58 on Java and from 14.39 to 6.10 on Python.

Li et al.~\cite{li2026exploring} found that the preferred generation length varies with reference solution length. In our datasets, reference summaries and commit messages average 20.81 and 14.28 sub-tokens, respectively, with 95.25\% and 99.88\% containing at most 64 sub-tokens. Given these short references, a larger generation limit may complicate predicting appropriate stopping positions and introduce redundant content, reducing $n$-gram precision.

Dream-Coder-v0-Instruct-7B, however, benefits from increasing $L$ from 64 to 512 on commit message generation, with BLEU rising from 11.39 to 18.32 on Java and from 8.11 to 16.77 on Python. ROUGE-L also improves in both languages. To examine whether these gains are driven by longer reference messages, we divide the samples in each language into two groups based on the median reference length, following the length-stratified analysis of Li et al.~\cite{li2026exploring}. Both metrics improve in both groups. On Python, the gains are even larger for shorter references, with BLEU and ROUGE-L increasing by 9.50 and 5.36 points, respectively, compared with 7.79 and 2.60 points for longer references.

Interestingly, despite the higher generation limit, the median output length decreases from 64 to 16 sub-tokens on Java and from 64 to 15 on Python, approaching the respective median reference lengths of 14 and 12 sub-tokens. These results suggest that the gains are associated with more concise outputs rather than the additional capacity to accommodate longer messages.

\begin{figure*}[tbp]
\centering
\includegraphics[width=\linewidth]{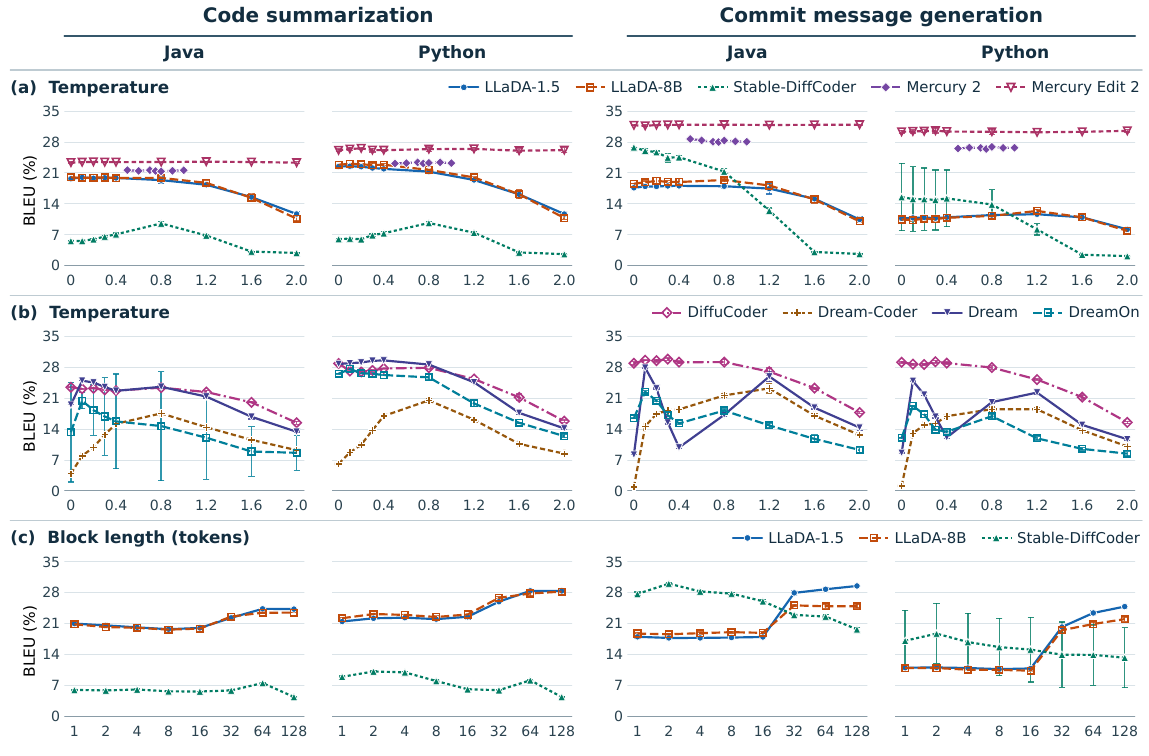}
\caption{Hyperparameter analysis of dLLMs on CS and CMG in terms of BLEU. Panels (a) and (b) show the effect of temperature ($\tau$) for different groups of models, while panel (c) shows the effect of block length ($B$). Error bars represent one standard deviation across runs where available.}
\label{fig:rq2-temperature-block-bleu}
\Description{For CMG, BLEU increases sharply for the LLaDA models as block length rises from 16 to 32. Stable-DiffCoder reaches its highest BLEU at a block length of two.}
\end{figure*}

\begin{figure*}[tbp]
\centering
\includegraphics[width=\linewidth]{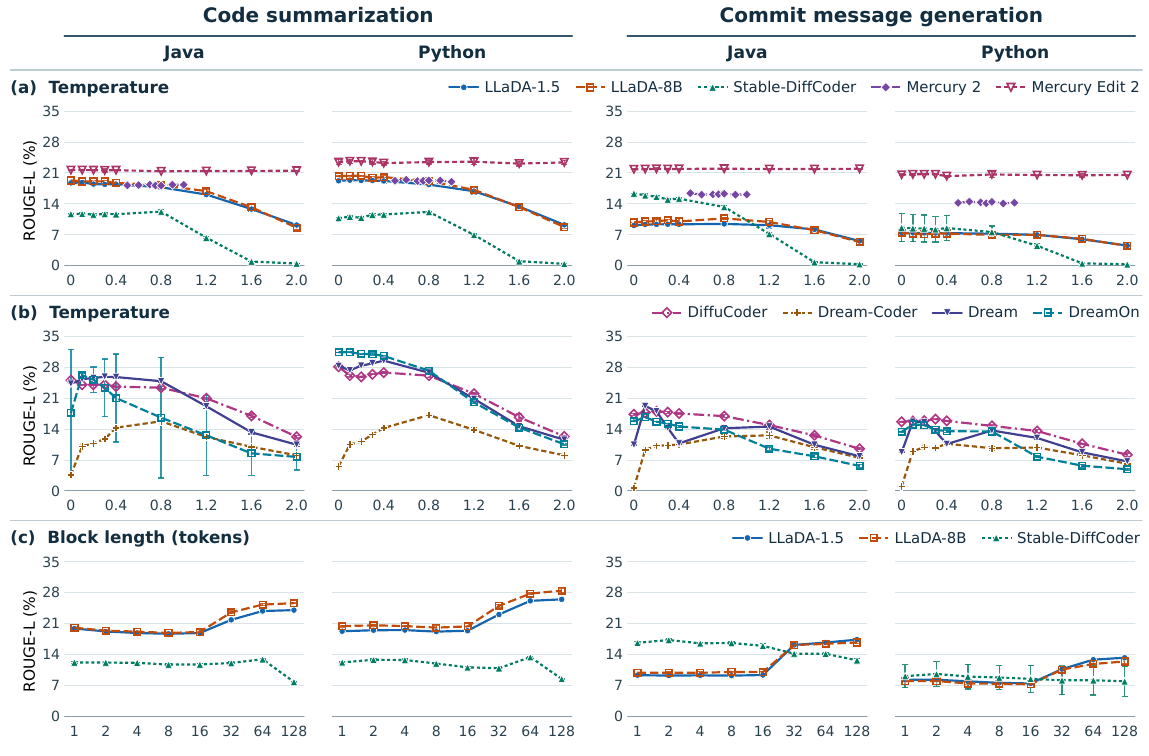}
\caption{Hyperparameter analysis of dLLMs on CS and CMG in terms of ROUGE-L. Panels (a) and (b) show the effect of temperature ($\tau$) for different groups of models, while panel (c) shows the effect of block length ($B$). Error bars represent one standard deviation across runs where available.}
\label{fig:rq2-temperature-block-rouge}
\Description{For both tasks and languages, ROUGE-L decreases for all seven open-weight models as temperature increases from 1.2 to 1.6 and then to 2.0.}
\end{figure*}

\textbf{(2) Larger blocks benefit the two LLaDA models on CMG but can hurt Stable-DiffCoder.}
For both LLaDA models, BLEU varies by less than 0.60 points in either language as $B$ increases from 1 to 16. Increasing $B$ from 16 to 32 raises BLEU for LLaDA-1.5 by 10.00 points on Java and 9.40 on Python. For LLaDA-8B-Instruct, the gains are 6.22 points on Java and 9.16 on Python. ROUGE-L also increases for both models in both languages (Figures~\ref{fig:rq2-temperature-block-bleu} and~\ref{fig:rq2-temperature-block-rouge}).

For Stable-DiffCoder-8B-Instruct, both metrics reach their highest observed means at $B=2$ for CMG in both languages. Increasing $B$ from 2 to 128 reduces mean BLEU from 30.03 to 19.68 on Java and from 18.70 to 13.24 on Python. The large error bars on Python indicate substantial variation across runs.

\textbf{(3) Random remasking benefits most models on CS, but neither strategy consistently leads on CMG.}
We average Java and Python scores equally for each of the seven dLLMs in Table~\ref{tab:remasking-comparison}. On CS, random remasking improves both metrics for four models, while the other three gain on one metric and lose on the other. On CMG, three models score higher on both metrics with random remasking and three with entropy-based remasking. The remaining model favors a different strategy for each metric.

On CMG, switching from entropy-based to random remasking raises BLEU for Dream-Coder-v0-Instruct-7B by 8.51 points on Java and 8.30 on Python. For Stable-DiffCoder-8B-Instruct, BLEU falls by 5.15 and 0.22 points, respectively. Even the direction of the effect can depend on the language. For LLaDA-8B-Instruct, the same switch lowers BLEU by 0.70 points and ROUGE-L by 0.59 on Java but raises them by 7.10 and 2.47 points on Python.

\begin{table*}[tbp]
\centering
\caption{Effect of remasking strategy on code summarization and commit message generation.}
\label{tab:remasking-comparison}
\footnotesize
\setlength{\tabcolsep}{3pt}
\renewcommand{\arraystretch}{1.13}
\newcommand{\rqRemaskStat}[2]{$#1$\,{\scriptsize$\pm\,#2$}}
\resizebox{\linewidth}{!}{%
\begin{tabular}{@{}ll*{8}{c}@{}}
\toprule
& & \multicolumn{4}{c}{Code summarization} & \multicolumn{4}{c}{Commit message generation} \\
\cmidrule(lr){3-6}\cmidrule(lr){7-10}
& & \multicolumn{2}{c}{Java} & \multicolumn{2}{c}{Python} & \multicolumn{2}{c}{Java} & \multicolumn{2}{c}{Python} \\
\cmidrule(lr){3-4}\cmidrule(lr){5-6}\cmidrule(lr){7-8}\cmidrule(lr){9-10}
Model & Strategy & BLEU (\%) & ROUGE-L (\%) & BLEU (\%) & ROUGE-L (\%) & BLEU (\%) & ROUGE-L (\%) & BLEU (\%) & ROUGE-L (\%) \\
\midrule
\multirow{3}{*}{LLaDA-1.5} & Entropy & \rqRemaskStat{19.99}{0.09} & \rqRemaskStat{18.84}{0.11} & \rqRemaskStat{\mathbf{22.52}}{0.49} & \rqRemaskStat{\mathbf{19.36}}{0.22} & \rqRemaskStat{17.94}{0.28} & \rqRemaskStat{9.32}{0.11} & \rqRemaskStat{10.81}{0.11} & \rqRemaskStat{7.41}{0.23} \\
 & Random & \rqRemaskStat{\mathbf{20.87}}{0.50} & \rqRemaskStat{\mathbf{19.35}}{0.39} & \rqRemaskStat{21.85}{0.67} & \rqRemaskStat{19.11}{0.21} & \rqRemaskStat{\mathbf{19.41}}{0.13} & \rqRemaskStat{\mathbf{10.12}}{0.18} & \rqRemaskStat{\mathbf{17.32}}{0.09} & \rqRemaskStat{\mathbf{9.29}}{0.21} \\
 & $\Delta$ & $+0.89$ & $+0.51$ & $-0.67$ & $-0.25$ & $+1.47$ & $+0.80$ & $+6.51$ & $+1.88$ \\
\midrule
\multirow{3}{*}{LLaDA-8B} & Entropy & \rqRemaskStat{19.85}{0.21} & \rqRemaskStat{19.06}{0.25} & \rqRemaskStat{\mathbf{23.04}}{0.01} & \rqRemaskStat{\mathbf{20.34}}{0.04} & \rqRemaskStat{\mathbf{18.88}}{0.26} & \rqRemaskStat{\mathbf{9.98}}{0.18} & \rqRemaskStat{10.32}{0.22} & \rqRemaskStat{7.22}{0.23} \\
 & Random & \rqRemaskStat{\mathbf{21.18}}{0.48} & \rqRemaskStat{\mathbf{20.14}}{0.36} & \rqRemaskStat{22.31}{0.09} & \rqRemaskStat{19.70}{0.48} & \rqRemaskStat{18.18}{0.40} & \rqRemaskStat{9.39}{0.39} & \rqRemaskStat{\mathbf{17.42}}{0.70} & \rqRemaskStat{\mathbf{9.68}}{0.22} \\
 & $\Delta$ & $+1.33$ & $+1.08$ & $-0.73$ & $-0.64$ & $-0.70$ & $-0.59$ & $+7.10$ & $+2.47$ \\
\midrule
\multirow{3}{*}{Stable-DiffCoder} & Entropy & \rqRemaskStat{5.58}{0.08} & \rqRemaskStat{11.72}{0.17} & \rqRemaskStat{6.10}{0.09} & \rqRemaskStat{11.06}{0.22} & \rqRemaskStat{\mathbf{26.04}}{0.45} & \rqRemaskStat{\mathbf{15.93}}{0.46} & \rqRemaskStat{\mathbf{15.08}}{7.35} & \rqRemaskStat{8.46}{3.06} \\
 & Random & \rqRemaskStat{\mathbf{8.12}}{0.46} & \rqRemaskStat{\mathbf{13.40}}{0.31} & \rqRemaskStat{\mathbf{8.99}}{0.30} & \rqRemaskStat{\mathbf{14.12}}{0.28} & \rqRemaskStat{20.89}{0.46} & \rqRemaskStat{13.44}{0.35} & \rqRemaskStat{14.86}{5.04} & \rqRemaskStat{\mathbf{8.72}}{2.41} \\
 & $\Delta$ & $+2.53$ & $+1.68$ & $+2.89$ & $+3.06$ & $-5.15$ & $-2.49$ & $-0.22$ & $+0.26$ \\
\midrule
\multirow{3}{*}{DiffuCoder} & Entropy & \rqRemaskStat{23.13}{0.11} & \rqRemaskStat{\mathbf{24.03}}{0.06} & \rqRemaskStat{27.14}{0.11} & \rqRemaskStat{\mathbf{26.12}}{0.31} & \rqRemaskStat{\mathbf{29.61}}{0.02} & \rqRemaskStat{\mathbf{17.72}}{0.09} & \rqRemaskStat{\mathbf{28.72}}{0.19} & \rqRemaskStat{\mathbf{15.84}}{0.05} \\
 & Random & \rqRemaskStat{23.13}{0.33} & \rqRemaskStat{23.83}{0.18} & \rqRemaskStat{\mathbf{27.94}}{0.17} & \rqRemaskStat{25.66}{0.49} & \rqRemaskStat{27.63}{1.15} & \rqRemaskStat{16.57}{0.90} & \rqRemaskStat{27.03}{0.31} & \rqRemaskStat{15.04}{0.18} \\
 & $\Delta$ & $0.00$ & $-0.20$ & $+0.80$ & $-0.46$ & $-1.98$ & $-1.15$ & $-1.69$ & $-0.80$ \\
\midrule
\multirow{3}{*}{Dream} & Entropy & \rqRemaskStat{\mathbf{24.96}}{0.00} & \rqRemaskStat{25.30}{0.00} & \rqRemaskStat{28.94}{0.00} & \rqRemaskStat{27.32}{0.00} & \rqRemaskStat{\mathbf{27.90}}{0.13} & \rqRemaskStat{\mathbf{19.22}}{0.03} & \rqRemaskStat{\mathbf{24.93}}{0.20} & \rqRemaskStat{\mathbf{15.67}}{0.02} \\
 & Random & \rqRemaskStat{22.86}{0.43} & \rqRemaskStat{\mathbf{26.07}}{0.23} & \rqRemaskStat{\mathbf{29.12}}{0.56} & \rqRemaskStat{\mathbf{28.64}}{0.19} & \rqRemaskStat{18.81}{0.82} & \rqRemaskStat{17.46}{0.46} & \rqRemaskStat{18.71}{0.23} & \rqRemaskStat{14.23}{0.29} \\
 & $\Delta$ & $-2.10$ & $+0.77$ & $+0.18$ & $+1.32$ & $-9.10$ & $-1.76$ & $-6.22$ & $-1.45$ \\
\midrule
\multirow{3}{*}{Dream-Coder} & Entropy & \rqRemaskStat{7.94}{0.00} & \rqRemaskStat{10.12}{0.00} & \rqRemaskStat{8.70}{0.00} & \rqRemaskStat{10.52}{0.00} & \rqRemaskStat{14.63}{0.00} & \rqRemaskStat{9.29}{0.00} & \rqRemaskStat{13.05}{0.11} & \rqRemaskStat{8.97}{0.07} \\
 & Random & \rqRemaskStat{\mathbf{15.47}}{0.20} & \rqRemaskStat{\mathbf{14.52}}{0.42} & \rqRemaskStat{\mathbf{17.67}}{0.50} & \rqRemaskStat{\mathbf{15.18}}{0.95} & \rqRemaskStat{\mathbf{23.14}}{0.20} & \rqRemaskStat{\mathbf{12.79}}{0.31} & \rqRemaskStat{\mathbf{21.34}}{0.52} & \rqRemaskStat{\mathbf{12.48}}{0.34} \\
 & $\Delta$ & $+7.53$ & $+4.40$ & $+8.98$ & $+4.66$ & $+8.51$ & $+3.50$ & $+8.30$ & $+3.51$ \\
\midrule
\multirow{3}{*}{DreamOn} & Entropy & \rqRemaskStat{20.43}{1.81} & \rqRemaskStat{\mathbf{26.21}}{0.48} & \rqRemaskStat{\mathbf{27.62}}{0.01} & \rqRemaskStat{\mathbf{31.43}}{0.05} & \rqRemaskStat{22.48}{0.12} & \rqRemaskStat{\mathbf{16.62}}{0.08} & \rqRemaskStat{19.25}{0.01} & \rqRemaskStat{\mathbf{15.05}}{0.05} \\
 & Random & \rqRemaskStat{\mathbf{21.98}}{0.94} & \rqRemaskStat{25.48}{0.85} & \rqRemaskStat{27.05}{0.49} & \rqRemaskStat{29.81}{0.27} & \rqRemaskStat{\mathbf{22.81}}{0.57} & \rqRemaskStat{16.59}{0.17} & \rqRemaskStat{\mathbf{19.75}}{0.42} & \rqRemaskStat{14.74}{0.77} \\
 & $\Delta$ & $+1.55$ & $-0.73$ & $-0.56$ & $-1.63$ & $+0.33$ & $-0.03$ & $+0.49$ & $-0.31$ \\
\bottomrule
\end{tabular}%
}
\par\smallskip
\begin{minipage}{\linewidth}\footnotesize
\textit{Notes.} Entries show the mean $\pm$ sample standard deviation. Bold marks the higher displayed mean. We compute $\Delta$ as the score under random remasking minus the score under entropy-based remasking before rounding. Each mean uses three runs except for Dream-Coder-v0-Instruct-7B under entropy-based remasking on Java CS, which uses two. For DreamOn-v0-7B on Java CMG, we compare both strategies at $L=128$, $S=128$, $\tau=0.1$, and $B=1$. Two timeouts in one run with entropy-based remasking count as zero.
\end{minipage}
\end{table*}

\textbf{(4) Moderate increases in temperature can help some models, whereas high temperatures reduce both scores for the open-weight dLLMs.}
On CS, raising $\tau$ from 0 to 0.8 improves both BLEU and ROUGE-L for Stable-DiffCoder-8B-Instruct and Dream-Coder-v0-Instruct-7B in both languages. For Stable-DiffCoder-8B-Instruct, BLEU rises from 5.57 to 9.56 on Java and from 6.00 to 9.65 on Python. The increase is larger for Dream-Coder-v0-Instruct-7B: BLEU rises from 3.91 to 17.56 on Java and from 6.13 to 20.51 on Python. Its ROUGE-L rises from 3.59 to 15.76 on Java and from 5.56 to 17.16 on Python.

At higher temperatures, the models show a common pattern. For all seven open-weight dLLMs, both scores fall on CS and CMG in both languages as $\tau$ increases from 1.2 to 1.6 and again from 1.6 to 2.0 (Figures~\ref{fig:rq2-temperature-block-bleu} and~\ref{fig:rq2-temperature-block-rouge}).

\textbf{(5) Additional diffusion steps improve both metrics more often on CMG than on CS, with diminishing gains at higher step counts.}
We compare six dLLMs separately on Java and Python, giving 12 comparisons per task (Figures~\ref{fig:rq3-length-steps-bleu} and~\ref{fig:rq3-length-steps-rouge}, row~(c)). Raising $S$ from 16 to 64 improves both metrics in seven comparisons for CS and nine for CMG. From 64 to 256 steps, both metrics improve in only two comparisons for CS but in ten for CMG. From 256 to 512 steps, the mean absolute changes in BLEU and ROUGE-L are 0.075 and 0.052 points for CS and 0.134 and 0.054 points for CMG.

At a fixed generation limit, additional diffusion steps allow the model to resolve fewer output positions at a time~\cite{li2026exploring}. This may help on CMG when the wording must capture both the operation and the direction of a change. For example, one Java diff replaces \texttt{signalNeeded.set(true)} with \texttt{signalNeeded.getAndSet(true)}. Both calls use the same flag and argument, but the reference message identifies the newly introduced method, \texttt{getAndSet}, rather than the original method, \texttt{set}.

LLaDA-1.5 and LLaDA-8B-Instruct illustrate how the gains level off. In both languages, their highest observed ROUGE-L scores occur at 64 steps for CS and 256 for CMG. On CMG, increasing $S$ from 64 to 256 raises ROUGE-L for LLaDA-1.5 by 2.19 points on Java and 2.47 on Python. Increasing $S$ to 512 changes the Python score from 7.41 to 7.40. Since additional steps yield little improvement on CS, RQ3 examines how much decoding time can be saved by reducing the step count on that task.

\begin{answerbox}
\textbf{Answer to RQ2:} We compared the nine dLLMs at generation limits of 64 and 1,024 tokens separately on Java and Python. For each task, both metrics improved in only five of the 18 comparisons. For the six dLLMs tested at different step counts in both languages, raising the count from 64 to 256 improved both metrics in ten of the 12 comparisons for commit message generation but only two for code summarization. Beyond 256 steps, scores changed little on average. The effects of block length and remasking varied by model and task. Increasing temperature from 1.2 to 2.0 reduced both scores for all seven open-weight dLLMs.
\end{answerbox}

\subsection{RQ3: Inference Efficiency of dLLMs}\label{sec:rq3-computational-and-time-efficiency}

\noindent\textbf{Setting.} We evaluate three dLLMs and two AR LLMs on a sample of 30 Python functions from the CS dataset using a single NVIDIA GeForce RTX 4090. For each record, we measure decoding time, compute throughput as the number of generated tokens divided by decoding time, and estimate computational cost (Section~\ref{sec:study-design}). Within each configuration, we first average each metric over records for the same function, if repeated. We then average over the distinct functions, giving each function equal weight.

For LLaDA-1.5, LLaDA-8B-Instruct, and Stable-DiffCoder-8B-Instruct, we vary $S\in\{16,32,64,128,256,512\}$ at $L=256$ and $L\in\{64,128,256,512,1024,2048\}$ at $S=256$. We use one-shot prompts, entropy-based remasking, $B=16$, and $\tau=0.1$. We also tested $S=8$ at $L=256$. None of the models generated any tokens for any of the 30 functions at this setting, so we excluded it from the efficiency comparison.
Each reported configuration covers 30 distinct functions except for two settings of LLaDA-1.5. At $S=512$ and $L=256$, the 30 records cover 28 distinct functions because two functions each appear twice. At $S=256$ and $L=2048$, records are available for 29 distinct functions.

For DeepSeek-R1-Distill-Llama-8B and Qwen3-8B, we use greedy decoding with and without caching attention keys and values (KV caching). We cap the number of newly generated tokens at 256, excluding the prompt. Decoding can stop before this limit. With caching enabled, 24 of the 30 outputs from DeepSeek-R1-Distill-Llama-8B reach the limit, whereas Qwen3-8B generates between 13 and 31 tokens per function. We therefore report both throughput and decoding time per function.
\begin{table*}[tbp]
\centering
\caption{Inference efficiency on 30 Python functions for CS. The maximum generation length is 256 tokens for all models, and the three dLLMs use 256 diffusion steps.}
\label{tab:rq2-efficiency}
\footnotesize
\setlength{\tabcolsep}{2.8pt}
\renewcommand{\arraystretch}{1.09}
\begin{tabular*}{\linewidth}{@{\extracolsep{\fill}}llrrrr@{}}
\toprule
Model & Schedule & Output & TFLOPs/sample & Tokens/s & s/sample \\
\midrule
LLaDA-1.5 & Full & 256.00 & 1,845.55 & 15.47 & 16.97 \\
LLaDA-8B-Instruct & Full & 256.00 & 1,845.55 & 15.08 & 17.42 \\
Stable-DiffCoder-8B-Instruct & Block & 248.00 & 67.54 & 37.14 & 6.68 \\
\midrule
\multirow{2}{*}{DeepSeek-R1-Distill-Llama-8B} & KV off & 250.47 & 1,077.86 & 26.36 & 9.86 \\
 & KV on & 249.73 & 6.14 & 51.81 & 4.82 \\
\midrule
\multirow{2}{*}{Qwen3-8B} & KV off & 21.00 & 58.32 & 32.20 & 0.70 \\
 & KV on & 21.00 & 2.82 & 45.80 & 0.47 \\
\bottomrule
\end{tabular*}
\par\smallskip
\begin{minipage}{\linewidth}\footnotesize
\textit{Notes.} Full and Block denote the full-sequence and block-cached schedules assumed when estimating TFLOPs. KV on and KV off indicate whether the AR model uses KV caching. Output is the mean recorded token count per function. We average per-function throughput and decoding time separately.
\end{minipage}
\end{table*}

\begin{figure*}[tbp]
\centering
\includegraphics[width=\linewidth]{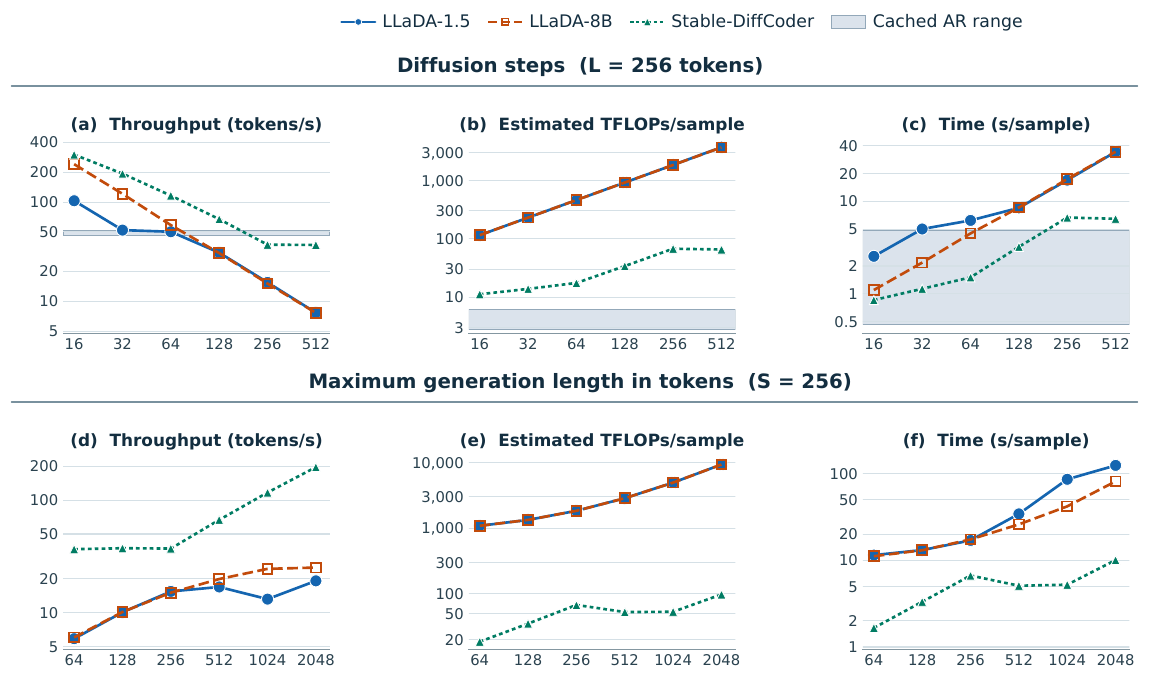}
\caption{Inference efficiency on Python CS. Panels~(a)--(c) vary the number of diffusion steps ($S$) at $L=256$; panels~(d)--(f) vary the maximum generation length ($L$) at $S=256$. The columns show throughput, estimated TFLOPs per function, and mean decoding time per function. Shaded bands span the means of the two AR models with KV caching at $L=256$. All axes use logarithmic scales.}
\label{fig:rq2-efficiency}
\Description{At 256 diffusion steps, none of the three dLLMs exceeds either cached AR model in throughput. At 16 steps, all three exceed both, but none completes a summary faster on average than Qwen3-8B with KV caching.}
\end{figure*}

\noindent\textbf{Results and Analyses.}
Table~\ref{tab:rq2-efficiency} compares the five models at a maximum generation length of 256 tokens. Figure~\ref{fig:rq2-efficiency} shows how the efficiency of the three dLLMs varies with the number of diffusion steps and the maximum generation length.

\textbf{(1) At the reference settings, the AR LLMs with KV caching achieve higher throughput than the dLLMs.}
At $L=256$ and $S=256$, the three dLLMs process between 15.08 and 37.14 tokens per second. With KV caching, DeepSeek-R1-Distill-Llama-8B processes 51.81 tokens per second and Qwen3-8B processes 45.80. Without caching, their rates fall to 26.36 and 32.20, respectively. Only Stable-DiffCoder-8B-Instruct exceeds both uncached rates. It still takes longer per function than Qwen3-8B without caching (6.68 versus 0.70 seconds).

\textbf{(2) Throughput varies substantially across dLLMs even at the same step count and generation limit.}
Stable-DiffCoder-8B-Instruct processes 37.14 tokens/s, compared with 15.47 for LLaDA-1.5 and 15.08 for LLaDA-8B-Instruct. It also takes less time per function (6.68 seconds versus 16.97 and 17.42 seconds, respectively). The computational cost estimates reflect different decoding schedules. Under the full-sequence schedule, each LLaDA model processes the entire sequence at every step. Under the block-cached schedule, Stable-DiffCoder-8B-Instruct reuses previously computed keys and values for completed blocks. These assumptions yield estimates of 1,845.55 TFLOPs per function for each LLaDA model and 67.54 for Stable-DiffCoder-8B-Instruct.

\textbf{(3) With fewer diffusion steps, dLLMs can surpass AR LLMs with KV caching in throughput.}
At $L=256$, only Stable-DiffCoder-8B-Instruct exceeds both cached AR models at 128 steps, reaching 67.22 tokens per second. At 64 steps, LLaDA-8B-Instruct also exceeds both at 58.50 tokens per second, while LLaDA-1.5 falls between them at 50.19. At 32 steps, even the slowest of the three, LLaDA-1.5, reaches 52.14 tokens per second, just above the higher cached AR rate of 51.81 (Figure~\ref{fig:rq2-efficiency}a).

With fewer denoising steps, the model can resolve more positions per update and requires fewer sequential updates~\cite{li2026exploring}. At 16 steps, throughput ranges from 103.02 to 300.91 tokens/s. Stable-DiffCoder-8B-Instruct achieves 8.10 times its throughput at 256 steps. Its estimated cost falls from 67.54 to 11.19 TFLOPs per function, still above the 6.14 and 2.82 TFLOPs estimated for the two cached AR models.

\textbf{(4) Higher throughput does not always shorten decoding time.}
At $S=16$, all three dLLMs process more tokens per second than Qwen3-8B with KV caching, yet each takes longer per function. Even Stable-DiffCoder-8B-Instruct, the fastest of the three, takes 0.86 seconds compared with 0.47 seconds for Qwen3-8B. The two models record an average of 256 and 21 output tokens per function, respectively. A higher token rate need not offset this difference in output length.

The same distinction applies to Stable-DiffCoder-8B-Instruct at $S=256$ (Figure~\ref{fig:rq2-efficiency}, panels~(d)--(f)). Raising $L$ from 1,024 to 2,048 increases throughput from 116.67 to 196.01 tokens per second. Mean decoding time also increases, from 5.23 to 10.06 seconds per function, as the mean output grows from 637.20 to 1,980.60 tokens.

\textbf{(5) Reducing the step count can shorten decoding time at the expense of BLEU on CS.}
At $L=256$, reducing $S$ from 256 to 64 shortens mean decoding time for all three models. In the separate RQ2 evaluation of CS on Python, ROUGE-L increases for all three over the same interval (Figures~\ref{fig:rq3-length-steps-bleu} and~\ref{fig:rq3-length-steps-rouge}). For LLaDA-1.5, decoding time falls from 16.97 to 6.22 seconds per function, while BLEU changes little (22.52 to 22.55) and ROUGE-L rises from 19.36 to 20.26.

At 16 steps, LLaDA-1.5 takes 2.55 seconds per function, but BLEU falls to 13.92 and ROUGE-L to 18.08. Both scores also decline for LLaDA-8B-Instruct relative to 64 steps. For Stable-DiffCoder-8B-Instruct, however, BLEU falls from 11.04 to 4.02 while ROUGE-L rises from 16.91 to 20.04. The timing and quality evaluations cover different sample sets, so these comparisons do not establish a speedup at matched quality.

\begin{answerbox}
\textbf{Answer to RQ3:} With a small step budget, the evaluated dLLMs can process more tokens per second than AR LLMs with KV caching. Higher throughput does not always shorten decoding time per function because output lengths differ. The dLLMs also incur higher estimated computational costs than the cached AR models in the step comparison. Reducing the step count too far can lower BLEU on CS.
\end{answerbox}

\subsection{RQ4: Performance of dLLMs on Long Inputs and Long Outputs}\label{sec:rq4-long-code-complex-changes-and-repository-documents}

\textbf{Motivation.} Code comprehension in practice often involves long code inputs, and repository-level documentation requires long outputs. RQ4 investigates whether dLLMs remain effective as the input context or the target repository document grows longer. Two complementary tasks are studied: \textsc{CU\_SA}, which targets long-input code understanding, and repository-README generation, which targets long-output document generation.

\subsubsection{Long-Code Input Evaluation}

\noindent\textbf{Setting.} \textsc{CU\_SA} serves as the long-code understanding benchmark. As summarized in Table~\ref{tab:cusa-cleaning}, we evaluate two groups of models: \emph{open-weight short-context models} and \emph{proprietary long-context models}. The first group includes LLaDA-1.5 and Dream-v0-Instruct-7B as representatives of two dLLM families, with Llama-2-7b-chat-hf as a similarly sized AR baseline. We evaluate these models across input lengths extending beyond their respective nominal context windows to examine their behavior under context-length extrapolation. The second group includes two dLLMs, Mercury 2 and Mercury Edit 2, with Claude Sonnet 4.5 as the AR baseline. For each model in this group, the maximum evaluated input length remains below its context window.

\begin{figure*}[t]
\centering
\includegraphics[width=\textwidth]{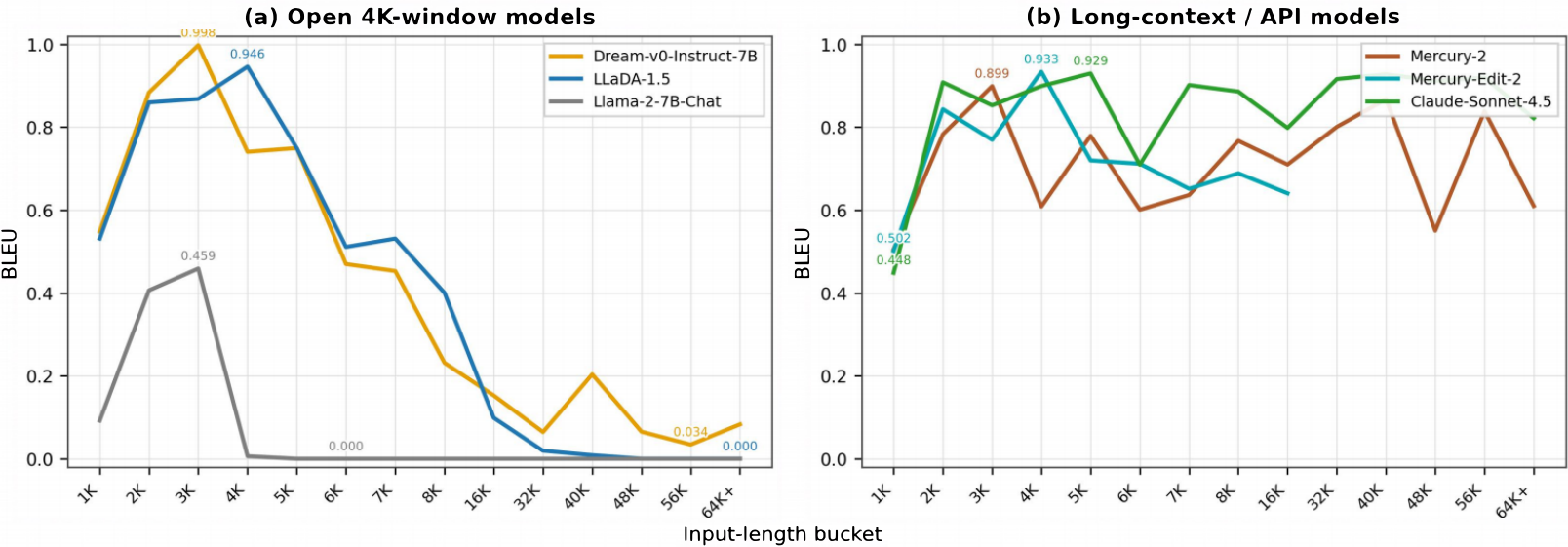}
\caption{\textsc{CU\_SA} BLEU after output preprocessing by input-length bucket; missing values are NA and each line labels at most its maximum, minimum, and two principal turning points.}
\label{fig:cusa-bleu}
\Description{In panel (a), Dream-v0-Instruct-7B and LLaDA-1.5 reach their highest BLEU scores in the 3K and 4K buckets, respectively. Llama-2-7b-chat-hf has no recorded outputs from the 6K bucket onward. In panel (b), Claude Sonnet 4.5 scores higher than Mercury 2 in every bucket from 8K onward.}
\end{figure*}

\begin{figure*}[t]
\centering
\includegraphics[width=\textwidth]{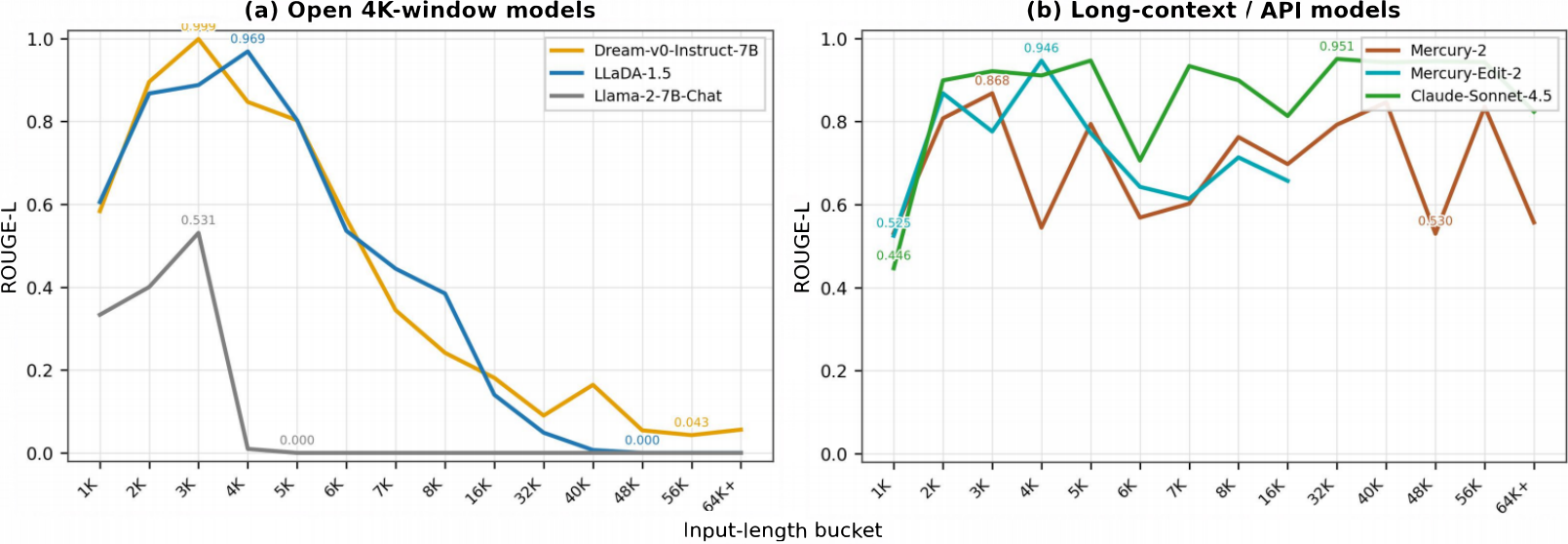}
\caption{\textsc{CU\_SA} ROUGE-L after output preprocessing by input-length bucket; missing values are NA and each line labels at most its maximum, minimum, and two principal turning points.}
\label{fig:cusa-rouge}
\Description{In panel (a), Dream-v0-Instruct-7B and LLaDA-1.5 reach their highest ROUGE-L scores in the 3K and 4K buckets, respectively. Llama-2-7b-chat-hf has no recorded outputs from the 6K bucket onward. In panel (b), Claude Sonnet 4.5 scores higher than Mercury 2 in every bucket from 8K onward.}
\end{figure*}

\noindent\textbf{Results and Analyses.} Sample-weighted scores before and after output preprocessing are shown in Table~\ref{tab:cusa-cleaning}, and the per-bucket trends in Figs.~\ref{fig:cusa-bleu} and~\ref{fig:cusa-rouge}.

\begin{table*}[t]
\centering
\caption{\textsc{CU\_SA} model groups, nominal context windows, and sample-weighted scores before and after output preprocessing.}
\label{tab:cusa-cleaning}
\footnotesize
\setlength{\tabcolsep}{4pt}
\begin{tabularx}{\textwidth}{
    >{\raggedright\arraybackslash}X
    c c c *{6}{c}
}
\toprule
\multirow{2}{*}[-2pt]{\textbf{Model}}
& \multirow{2}{*}[-2pt]{\textbf{Type}}
& \multirow{2}{*}[-2pt]{\shortstack{\textbf{Context window}\\\textbf{(tokens)}}}
& \multirow{2}{*}[-2pt]{\shortstack{\textbf{Evaluated}\\\textbf{samples}}}
& \multicolumn{3}{c}{\textbf{BLEU}}
& \multicolumn{3}{c}{\textbf{ROUGE-L}} \\
\cmidrule(lr){5-7}\cmidrule(lr){8-10}
& & &
& \textbf{Raw} & \textbf{Cleaned} & \textbf{Absolute $\Delta$}
& \textbf{Raw} & \textbf{Cleaned} & \textbf{Absolute $\Delta$} \\
\midrule

\multicolumn{10}{l}{
    \textit{Open-weight short-context models: inputs extend beyond each model's nominal context window}
} \\
\addlinespace[2pt]
LLaDA-\allowbreak{}1.5 & dLLM & 4K & 257 & 0.222 & 0.257 & +0.035 & 0.234 & 0.269 & +0.035 \\
Dream-\allowbreak{}v0-\allowbreak{}Instruct-\allowbreak{}7B & dLLM & 2K & 257 & 0.236 & 0.240 & +0.005 & 0.247 & 0.255 & +0.008 \\
Llama-\allowbreak{}2-\allowbreak{}7b-\allowbreak{}chat-\allowbreak{}hf & AR & 4K & 257 & 0.016 & 0.028 & +0.011 & 0.017 & 0.031 & +0.014 \\
\midrule

\multicolumn{10}{l}{
    \textit{Proprietary long-context models: evaluated inputs remain within each model's context window}
} \\
\addlinespace[2pt]
Mercury 2 & dLLM & 128K & 257 & 0.730 & 0.730 & +0.000 & 0.717 & 0.717 & +0.000 \\
Mercury Edit 2 & dLLM & 32K & 194\textsuperscript{*} & 0.683 & 0.683 & +0.000 & 0.701 & 0.701 & +0.000 \\
Claude Sonnet 4.5 & AR & 200K & 257 & 0.856 & \textbf{0.856} & +0.000 & 0.874 & \textbf{0.874} & +0.000 \\
\bottomrule
\end{tabularx}

\smallskip
\begin{minipage}{\textwidth}
\scriptsize
\textit{Notes.}
Overall scores are weighted by the number of samples in each input-length bucket. Absolute $\Delta$ denotes the absolute difference between cleaned and raw scores.
Llama-2-7b-chat-hf produced outputs for 26 of 257 inputs. The remaining 231 confirmed non-outputs were assigned zero scores.
For all models, the maximum generation length is $L=128$ when the reference output contains at most 128 tokens and $L=256$ otherwise. All other inference parameters follow the configurations selected in RQ2; chain-of-thought reasoning is disabled.
\textsuperscript{*}Under the API configuration used in our experiments,
Mercury Edit 2 accepts inputs of at most 16K tokens, limiting its evaluation
to 194 samples.
\end{minipage}
\end{table*}

\textbf{(1) Open-weight short-context models.}

\textbf{The evaluated dLLMs outperform the AR baseline both within and beyond their nominal context windows.} As shown in Figs.~\ref{fig:cusa-bleu} and~\ref{fig:cusa-rouge}, LLaDA-1.5 and Dream-v0-Instruct-7B achieve higher extraction scores than Llama-2-7b-chat-hf across the evaluated input-length buckets, including those within and beyond their respective nominal context windows. After output preprocessing, LLaDA-1.5 and Dream-v0-Instruct-7B obtain sample-weighted BLEU scores of 0.2568 and 0.2404, respectively, compared with 0.0276 for Llama-2-7b-chat-hf. The corresponding ROUGE-L scores are 0.2687, 0.2546, and 0.0313. These results show a consistent advantage for the two evaluated dLLMs over this AR baseline on the long-code extraction task.

\textbf{Both dLLMs retain some extraction capability on inputs beyond their nominal context windows.}
Dream-v0-Instruct-7B achieves its highest BLEU and ROUGE-L scores in the 3K bucket, whereas LLaDA-1.5 reaches its highest scores in the 4K bucket. Both models continue to obtain nonzero BLEU and ROUGE-L scores in longer input buckets, although their performance generally declines as input length increases.

\textbf{The two dLLMs differ in length robustness and instruction following.} After reaching their respective peak scores, both dLLMs show a gradual decline in performance as input length increases, with LLaDA-1.5 declining faster than Dream-v0-Instruct-7B. At longer input lengths, both models increasingly repeat code fragments, code-related phrases, or structural templates, eventually producing garbled output. LLaDA-1.5 also sometimes adds explanatory prose despite being explicitly instructed to output only the code structure. Output preprocessing improves its BLEU and ROUGE-L scores by approximately 0.035 each, the largest gains among the evaluated models (Table~\ref{tab:cusa-cleaning}).

\textbf{Interpreting over-length performance.} The mechanistic analysis in LongLLaDA offers a possible explanation for the observed extrapolation tolerance~\cite{liu2025longllada}. Under RoPE, bidirectional attention exposes diffusion models to both positive and negative relative positions during training, whereas causal attention in AR models exposes them to only one direction. This broader positional coverage can improve tolerance to unseen sequence lengths, helping explain why the evaluated dLLMs retain extraction performance beyond their nominal context windows of 2K for Dream-v0-Instruct-7B and 4K for LLaDA-1.5.

\textbf{(2) Proprietary long-context models.}

\textbf{Claude Sonnet 4.5 leads Mercury 2 in the longer input buckets.} Claude Sonnet 4.5 achieves higher BLEU and ROUGE-L than Mercury 2 in every bucket from 8K onward. In the 32K bucket, the BLEU scores are 0.9159 for Claude Sonnet 4.5 and 0.8005 for Mercury 2. In the 40K bucket, the corresponding scores are 0.9275 and 0.8672.

\subsubsection{Long-Output Evaluation through README Generation}

\noindent\textbf{Setting.} For README generation, generate-readme-eval provides complete Python-repository content and the corresponding human-written README as the target~\cite{patchedcodesreadme}. Mercury 2 and Claude Sonnet 4.5 are compared on the same 119 repositories across 12 reference-length buckets. For each repository, the maximum generation length is set to the upper boundary of its reference-length bucket, and the buckets and the shared repository set are fixed before any model output is generated. Mercury 2 is evaluated independently three times, whereas Claude Sonnet 4.5 is evaluated once. For each metric and bucket, the Mercury 2 three-run mean and pointwise minimum-to-maximum range are reported alongside the Claude Sonnet 4.5 result; this range is descriptive rather than a confidence interval.

\begin{figure*}[t]
\centering
\includegraphics[width=\textwidth]{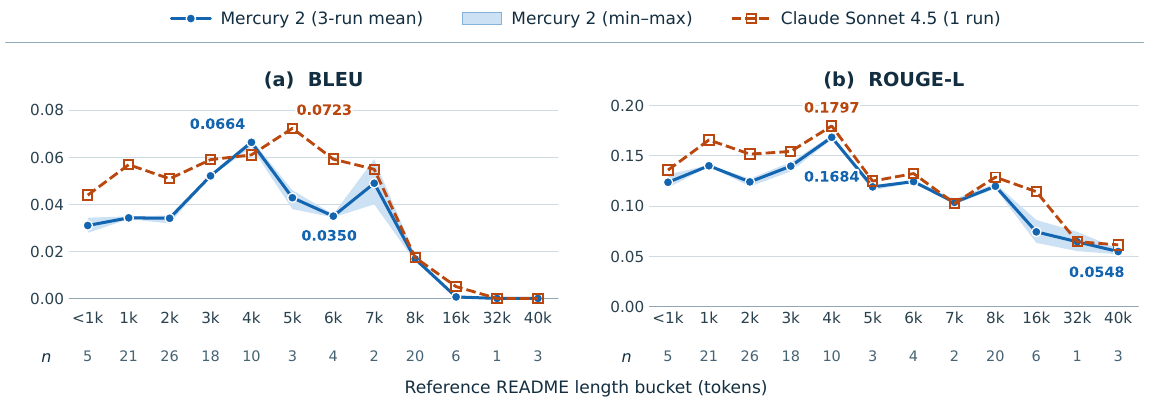}
\caption{Repository-README lexical overlap by reference-length bucket. a, BLEU. b, ROUGE-L. Mercury 2 is the mean of three runs with a pointwise minimum-to-maximum band; Claude Sonnet 4.5 is a single-run comparator. Numeric labels are restricted to extrema and major turning points.}
\label{fig:readme-lexical}
\Description{Two side-by-side line panels report README BLEU and ROUGE-L across twelve reference-length buckets. Mercury 2 includes a three-run minimum-to-maximum band, while Claude Sonnet 4.5 is a single-run comparator.}
\end{figure*}

\begin{figure*}[t]
\centering
\includegraphics[width=\textwidth]{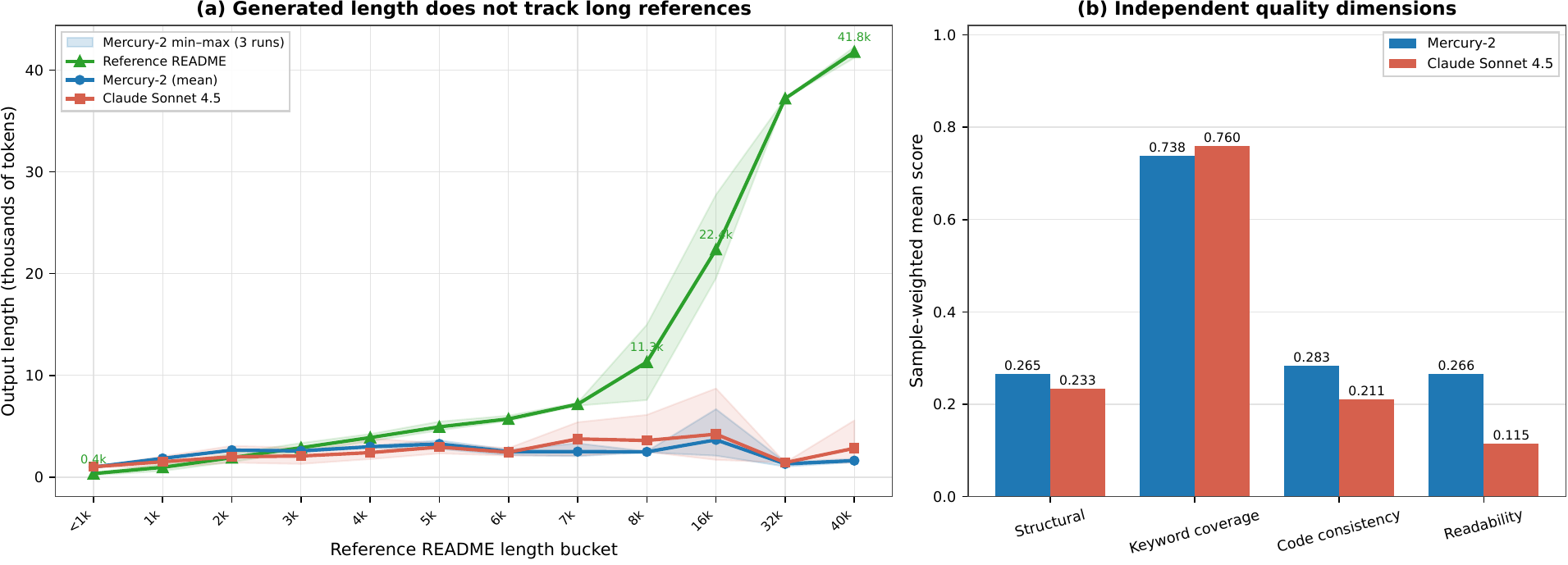}
\caption{README output length and auxiliary quality dimensions. a, Mean output length by reference-length bucket, in thousands of tokens. The Mercury 2 band spans three run-level bucket means; the reference and Claude Sonnet 4.5 bands span repository-level lengths within each bucket. These are different sources of variation, and none is a confidence interval. b, Sample-weighted structural similarity, keyword coverage, code consistency, and readability, reported separately. Mercury 2 is higher in structure, code consistency, and readability; Claude Sonnet 4.5 is higher in keyword coverage.}
\label{fig:readme-length-dimensions}
\Description{Panel a shows that reference lengths grow much faster than generated lengths, with separate run-level and repository-level range bands. Panel b compares four sample-weighted metrics: Mercury 2 scores 0.265 for structure, 0.738 for keyword coverage, 0.283 for code consistency, and 0.266 for readability; Claude Sonnet 4.5 scores 0.233, 0.760, 0.211, and 0.115, respectively.}
\end{figure*}

\begin{figure*}[t]
\centering
\includegraphics[width=\textwidth]{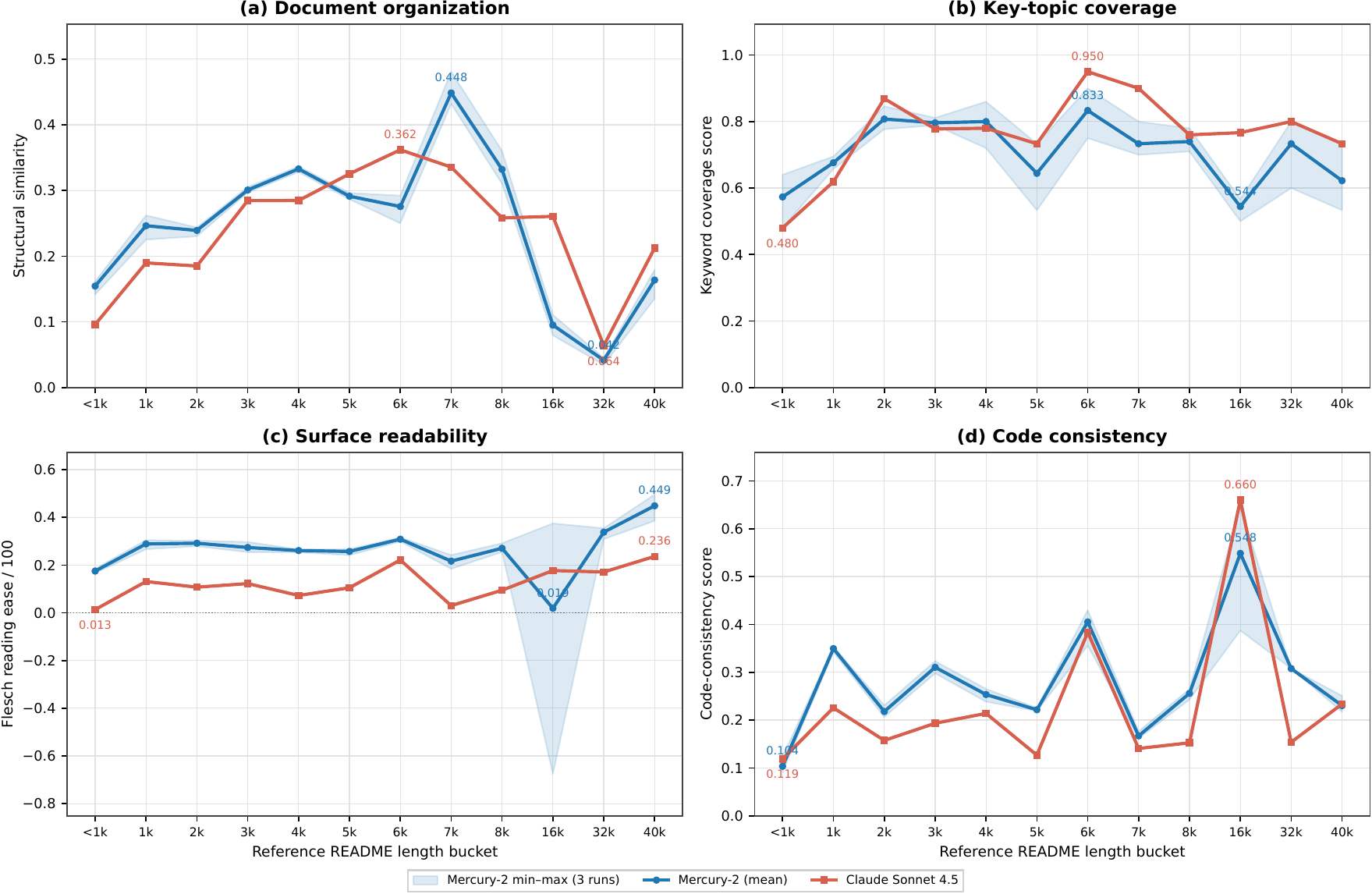}
\caption{README auxiliary metrics by reference-length bucket. a, Structural similarity. b, Topic-keyword coverage (information retention). c, Flesch Reading Ease divided by 100, without clipping to $[0,1]$. d, Code consistency as repository-identifier coverage. Mercury 2 is a three-run mean with a pointwise minimum-to-maximum band across run-level bucket means; Claude Sonnet 4.5 is a single-run comparator. Labels mark extrema and major turning points. The 16k readability band extends below zero, indicating high run-to-run variability; it is not a confidence interval. The longest buckets are sparse (32k: $n=1$; 40k: $n=3$).}
\label{fig:readme-aux-metrics}
\Description{Four line panels compare structure, keyword coverage, unclipped readability, and code consistency across twelve reference-length buckets. Mercury 2 includes a three-run range band. It leads on aggregate structure, identifier coverage, and readability, but its readability at 16k varies sharply across runs, while Claude Sonnet 4.5 has higher aggregate keyword coverage.}
\end{figure*}

\noindent\textbf{Results and Analyses.} Table~\ref{tab:readme-metrics-buckets} and Figure~\ref{fig:readme-lexical} report BLEU and ROUGE-L by reference length. Figure~\ref{fig:readme-length-dimensions} compares generated and reference lengths and summarizes the four auxiliary metrics. Table~\ref{tab:readme-quality-dimensions} reports the overall means for structural similarity, keyword coverage, code consistency, and readability. Figure~\ref{fig:readme-aux-metrics} shows these metrics by bucket. We weight each bucket by its number of repositories.

\begin{table*}[t]
\centering
\caption{Repository-README BLEU and ROUGE-L by reference-length bucket.}\label{tab:readme-metrics-buckets}
\small
\begin{tabularx}{\textwidth}{l@{\hspace{8pt}}c *{4}{>{\centering\arraybackslash}X}}
\toprule
\multirow{2}{*}{\textbf{Bucket}} & \multirow{2}{*}{\textbf{Evaluated samples}} & \multicolumn{2}{c}{\textbf{BLEU}} & \multicolumn{2}{c}{\textbf{ROUGE-L}} \\
\cmidrule(lr){3-4}\cmidrule(lr){5-6}
& & \textbf{Mercury 2} & \textbf{Claude Sonnet 4.5} & \textbf{Mercury 2} & \textbf{Claude Sonnet 4.5} \\
\midrule
$<1$k & 5 & 0.0310 & \textbf{0.0439} & 0.1237 & \textbf{0.1358} \\
1k & 21 & 0.0343 & \textbf{0.0568} & 0.1401 & \textbf{0.1657} \\
2k & 26 & 0.0341 & \textbf{0.0509} & 0.1241 & \textbf{0.1517} \\
3k & 18 & 0.0521 & \textbf{0.0590} & 0.1397 & \textbf{0.1543} \\
4k & 10 & \textbf{0.0664} & 0.0610 & 0.1684 & \textbf{0.1797} \\
5k & 3 & 0.0428 & \textbf{0.0723} & 0.1191 & \textbf{0.1248} \\
6k & 4 & 0.0350 & \textbf{0.0592} & 0.1244 & \textbf{0.1323} \\
7k & 2 & 0.0490 & \textbf{0.0549} & \textbf{0.1037} & 0.1027 \\
8k & 20 & 0.0168 & \textbf{0.0174} & 0.1197 & \textbf{0.1287} \\
16k & 6 & 0.0006 & \textbf{0.0050} & 0.0744 & \textbf{0.1143} \\
32k & 1 & $\mathbf{2.29\times10^{-11}}$ & $1.98\times10^{-13}$ & 0.06450 & \textbf{0.06454} \\
40k & 3 & $1.34\times10^{-9}$ & $\mathbf{1.40\times10^{-6}}$ & 0.0548 & \textbf{0.0615} \\
\bottomrule
\end{tabularx}
\par\smallskip
\begin{minipage}{\linewidth}\footnotesize
\textit{Note.} Each sample is a repository. Scores for Mercury 2 are means over three runs. Scores for Claude Sonnet 4.5 are from one run. Bold indicates the higher score for each metric within a bucket. We use scientific notation for very small BLEU values and an extra decimal place for ROUGE-L in the 32K bucket to distinguish the two scores.
\end{minipage}
\end{table*}

\begin{table*}[t]
\centering
\caption{Sample-weighted auxiliary quality dimensions for repository-README generation. Mercury 2 is the mean of three runs; Claude Sonnet 4.5 is a single run. Keyword coverage measures topic-keyword presence; code consistency measures the fraction of repository-defined function and class identifiers mentioned in the generated README. Readability is Flesch Reading Ease divided by 100, without clipping.}\label{tab:readme-quality-dimensions}
\small
\begin{tabularx}{\textwidth}{>{\raggedright\arraybackslash}X>{\raggedright\arraybackslash}X>{\centering\arraybackslash}X>{\centering\arraybackslash}X>{\centering\arraybackslash}X>{\centering\arraybackslash}X}
\toprule
\textbf{Model} & \textbf{n} & \textbf{Structural} & \textbf{Keyword coverage} & \textbf{Code Consistency} & \textbf{Readability} \\
\midrule
Mercury 2 & 119 & \textbf{0.265} & 0.738 & \textbf{0.283} & \textbf{0.266} \\
Claude Sonnet 4.5 & 119 & 0.233 & \textbf{0.760} & 0.211 & 0.115 \\
\bottomrule
\end{tabularx}
\end{table*}

\leavevmode\ding{182}~\textbf{Claude Sonnet 4.5 leads Mercury 2 on both lexical metrics.} Sample-weighted over 119 repositories, Mercury 2 obtains 0.03418 BLEU and 0.12702 ROUGE-L, compared with 0.04495 and 0.14534 for Claude Sonnet 4.5. Claude Sonnet 4.5 leads in 10 of 12 BLEU buckets and 11 of 12 ROUGE-L buckets. Mercury 2 exceeds Claude Sonnet 4.5 in BLEU at 4k and 32k, although both 32k scores are extremely small, and in ROUGE-L at 7k. Overall, Claude Sonnet 4.5 produces text with greater reference overlap under these metrics.

\leavevmode\ding{183}~\textbf{Generated length fails to track long reference READMEs, alongside declining lexical overlap.} Figure~\ref{fig:readme-length-dimensions}a shows reference lengths increasing to about 41.8K tokens in the 40k bucket, whereas generated documents remain in the low thousands and contract at 32k. BLEU is near zero for both models at 32k and 40k. ROUGE-L also declines but remains nonzero: at 40k, Mercury 2 and Claude Sonnet 4.5 obtain 0.0548 and 0.0615. Under-generation is therefore a plausible contributor to limited reference coverage, particularly for BLEU with its brevity penalty. The aggregate trends do not isolate output length from content selection, so the auxiliary metrics are examined separately.

\leavevmode\ding{184}~\textbf{Mercury 2 leads on structure, code consistency, and readability, whereas Claude Sonnet 4.5 has higher keyword coverage.} The sample-weighted means are 0.2649 versus 0.2333 for structural similarity, 0.2830 versus 0.2110 for code consistency, and 0.2664 versus 0.1146 for readability, favoring Mercury 2. Claude Sonnet 4.5 has the higher keyword-coverage score, 0.7597 versus 0.7378. Mercury 2 leads in structural similarity in 7 of 12 buckets and in code consistency in 9. These dimensions distinguish document organization and repository-identifier coverage from the presence of common topic keywords; none alone establishes the semantic completeness of a README. Keyword coverage does not collapse in the longest buckets: at 32k it is 0.7333 for Mercury 2 and 0.8000 for Claude Sonnet 4.5, even though their BLEU scores are near zero.

\leavevmode\ding{185}~\textbf{Mercury 2's readability advantage is broad but less stable at 16k.} Mercury 2 has the higher mean readability in 11 of 12 buckets. The exception is 16k ($n=6$), where its mean is 0.0189, below Claude Sonnet 4.5's 0.1772, and its three run-level bucket means span $-0.6753$ to $0.3748$. Flesch Reading Ease divided by 100 is not clipped, so negative values are valid outcomes of the metric. At 40k, Mercury 2 scores 0.4485 versus Claude Sonnet 4.5's 0.2363. Readability and code consistency also behave differently at 16k: both models reach their highest code-consistency means there (0.5484 and 0.6601), despite Mercury 2's low and variable readability. Identifier mention and surface reading ease thus capture different properties. The 32k and 40k buckets contain only one and three repositories, respectively, so their local changes should be read descriptively.

\textbf{Readability and Markdown formatting.}\label{sec:quantitative-attribution-of-formatting-and-readability-differences} A separate formatting audit records table and list use in the 119 complete outputs per run. Table use requires a Markdown header immediately followed by a separator row; list use requires at least one ordered or unordered list item. The categories can coexist. Table~\ref{tab:readme-format-readability} reports these formatting statistics independently of the auxiliary metric scores.

\leavevmode\ding{186}~\textbf{Mercury 2 favors tables, whereas Claude Sonnet 4.5 produces denser lists.} Table adoption is 93.0\%$\pm$2.6\% for Mercury 2 and 7.6\% for Claude Sonnet 4.5, a difference of 85.4 percentage points. Both models use lists in all outputs. Mercury 2 generates 23.3$\pm$1.1 table data rows and 37.4$\pm$0.4 list items per output, compared with 0.8 and 69.4 for Claude Sonnet 4.5. These counts identify formatting preferences; they do not quantify how much of the current readability difference is caused by sentence segmentation.

\begin{table*}[t]
\centering
\caption{README formatting preferences from the separate output-format audit. Mercury 2 has three runs, and Claude Sonnet 4.5 has one. These statistics describe formatting rather than a parser-corrected readability comparison.}
\label{tab:readme-format-readability}
\label{tab:readme-format-adoption}\label{tab:readability-corrections}\label{tab:readability-gap}
\small
\setlength{\tabcolsep}{2.5pt}
\renewcommand{\arraystretch}{1.02}
\begin{tabularx}{\textwidth}{@{}>{\raggedright\arraybackslash}Xrrrrr@{}}
\toprule
\textbf{Formatting metric} & \shortstack[r]{\textbf{Claude}\\\textbf{Sonnet 4.5}} & \multicolumn{4}{c}{\textbf{Mercury 2}} \\
 & Single run & Run 1 & Run 2 & Run 3 & Mean $\pm$ SD \\
\midrule
Table use (\%) & 7.6 & 95.8 & 90.8 & 92.4 & \textbf{93.0 $\pm$ 2.6} \\
Table rows/output & 0.8 & 24.6 & 22.6 & 22.7 & \textbf{23.3 $\pm$ 1.1} \\
List items/output & \textbf{69.4} & 37.1 & 37.9 & 37.2 & 37.4 $\pm$ 0.4 \\
\bottomrule
\end{tabularx}
\par\vspace{2pt}
\begin{minipage}{\textwidth}\footnotesize
\textit{Note.} Each run contains 119 outputs. SD is the sample standard deviation across three Mercury 2 runs. Both models use lists in 100.0\% of outputs (Mercury 2 SD: 0.0). Bold highlights the main formatting contrasts, not statistical significance.
\end{minipage}
\end{table*}

Mercury 2 scores 0.1518 points higher than Claude Sonnet 4.5 on the readability measure (Flesch Reading Ease divided by 100). The formatting counts alone do not establish how much tables or lists contribute to this difference.

\textbf{Interpretation.} The two models have distinct strengths in repository documentation. Claude Sonnet 4.5 more closely matches reference wording and has slightly higher topic-keyword coverage. Mercury 2 achieves higher aggregate structural similarity, repository-identifier coverage, and surface readability. Jointly conditioning masked response positions offers a plausible mechanism for coordinating document sections and repeated code entities, consistent with these strengths, although the comparison does not isolate decoding from differences in training. Both systems generate much shorter documents than the longest references. Consequently, long-output comprehension should be assessed through separate measures of reference overlap, organization, topic presence, code linkage, and readability rather than through lexical overlap alone.

\begin{answerbox}
\textbf{Answer to RQ4:} On CUSA, LLaDA-1.5 and Dream-v0-Instruct-7B achieve higher overall BLEU and ROUGE-L scores than Llama-2-7b-chat-hf. Both dLLMs retain some code extraction capability beyond their nominal context windows, although their performance generally declines as input length increases. Among the proprietary long-context models, Claude Sonnet 4.5 consistently outperforms Mercury 2 on both metrics in the longer input buckets.

In README generation, Claude Sonnet 4.5 has higher BLEU, ROUGE-L, and keyword coverage, whereas Mercury 2 has higher sample-weighted structural similarity, code consistency, and readability. Both under-generate the longest reference documents, and Mercury 2's readability varies sharply across runs at 16k. These complementary results indicate potential for diffusion-based long-output comprehension, without establishing superiority on every evaluation dimension.\end{answerbox}

\subsection{RQ5: dLLMs in Agentic Mode}\label{sec:rq5-tool-enabled-repository-agents}

\textbf{Motivation.} Many repository-level questions cannot be answered from a single code fragment, because the relevant evidence is spread across files and must be combined through several reasoning steps. RQ1--RQ4 evaluate dLLMs as standalone generators that receive a fixed input. RQ5 therefore evaluates a dLLM in agentic mode, in which it can search and inspect the repository over multiple turns, and compares it with an AR LLM in the same agent framework.

\noindent\textbf{Setting.} Mercury 2 is run on all 260 SWE-QA-Pro questions in two modes, Direct and Agent. Of these, 259 questions yield valid scores in both modes and are retained for the paired analysis. Both modes use the same question set and the fixed Mercury 2 configuration selected in RQ2. In Direct mode, the model answers each question without repository tools. In Agent mode, it follows the official SWE-QA-Pro workflow with Search, View, and constrained read-only command-line tools, retaining the official prompts, the 25-turn limit, and the 32K context budget. The Mercury 2 configuration is not further tuned on SWE-QA-Pro. The Claude Sonnet 4.5 results are reproduced from the SWE-QA-Pro publication and serve as the AR reference; because they were obtained under a different decoding configuration, the comparison between the two models is descriptive, whereas the Direct-to-Agent comparison of Mercury 2 holds the model and its configuration fixed. A GPT-5 judge scores each generated answer three times, and the three ratings are averaged per question before aggregation.

\begin{table*}[t]
\centering
\caption{RQ5 SWE-QA-Pro LLM-judge scores.}\label{tab:rq5-judge-scores}
\scriptsize
\begin{tabularx}{\textwidth}{>{\raggedright\arraybackslash}X>{\raggedright\arraybackslash}X>{\centering\arraybackslash}X>{\centering\arraybackslash}X>{\centering\arraybackslash}X>{\centering\arraybackslash}X>{\centering\arraybackslash}X>{\centering\arraybackslash}X}
\toprule
\textbf{Model} & \textbf{Mode} & \textbf{Correct\allowbreak{}ness} & \textbf{Complete\allowbreak{}ness} & \textbf{Relevance} & \textbf{Clarity} & \textbf{Reasoning} & \textbf{Overall} \\
\midrule
Mercury 2 & Direct & 2.82 & 2.69 & 8.56 & 8.88 & 7.02 & 29.98 \\
Mercury 2 & Agent & 6.94 & 6.17 & 9.27 & 8.92 & 7.91 & 39.22 \\
Claude Sonnet 4.5 & Direct & 3.34 & 2.74 & 8.65 & 8.12 & 4.84 & 27.69 \\
Claude Sonnet 4.5 & Agent & 7.34 & 7.36 & 8.88 & 9.03 & 8.06 & 40.67 \\
\bottomrule
\end{tabularx}
\par\smallskip
\begin{minipage}{\textwidth}\footnotesize
\textit{Note.} Mercury 2 scores are means over 259 questions with results in both modes. Each dimension is scored from 1 to 10. Overall scores sum the five dimensions before rounding and have a maximum of 50. The Claude Sonnet 4.5 scores are the published aggregates from Table~2 of Cai et al.~\cite{cai2026sweqapro}.
\end{minipage}
\end{table*}

\begin{figure*}[t]
\centering
\includegraphics[width=\textwidth]{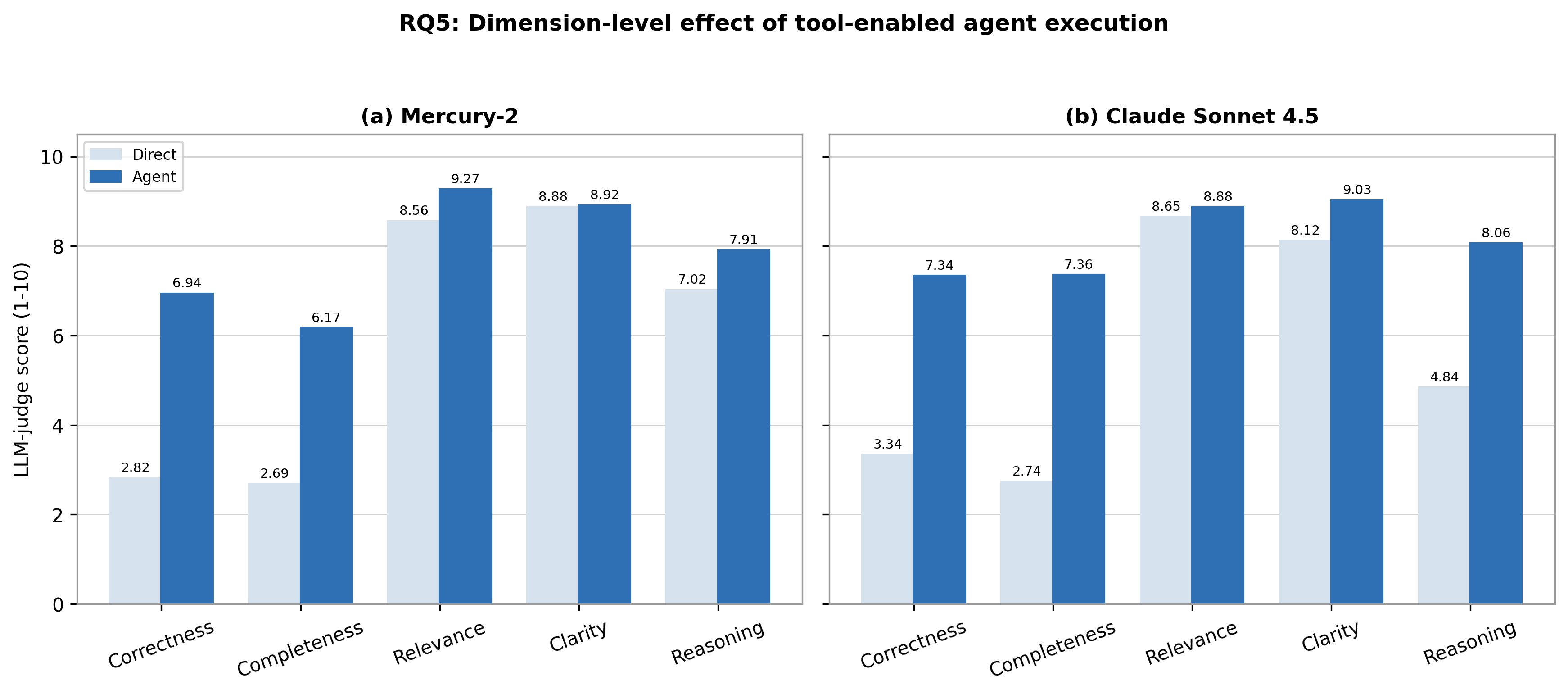}
\caption{RQ5 dimension-level judge scores in Direct and Agent modes for Mercury 2 and Claude Sonnet 4.5; every bar is labeled.}
\label{fig:rq5-dimensions}
\Description{Two grouped bar panels compare direct and tool-enabled agent scores for correctness, completeness, relevance, clarity, and reasoning. Both models improve with tools, with the largest gains in correctness and completeness.}
\end{figure*}

\begin{figure*}[t]
\centering
\includegraphics[width=0.65\textwidth]{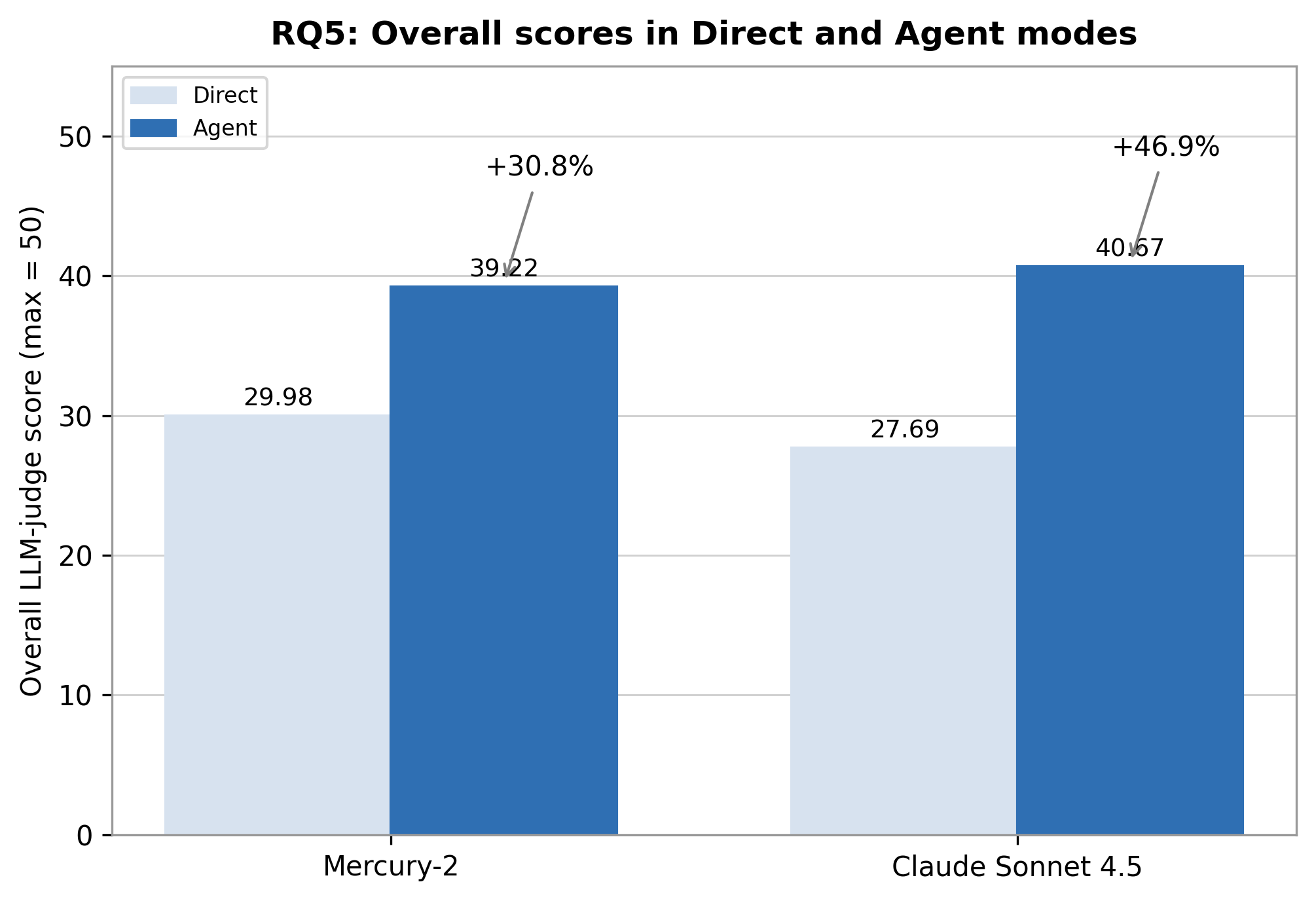}
\caption{RQ5 overall scores and Direct-to-Agent gains.}
\label{fig:rq5-overall}
\Description{The mean overall score for Mercury 2 increases from 29.98 in Direct mode to 39.22 in Agent mode, a relative gain of 30.8 percent. The published score for Claude Sonnet 4.5 increases from 27.69 to 40.67, a relative gain of 46.9 percent.}
\end{figure*}

\noindent\textbf{Results and Analyses.} The results are shown in Table~\ref{tab:rq5-judge-scores}, Table~\ref{tab:rq5_question_types}, Fig.~\ref{fig:rq5-dimensions}, and Fig.~\ref{fig:rq5-overall}.

\leavevmode\ding{182}~\textbf{In agentic mode, the dLLM Mercury 2 comes close to the AR model Claude Sonnet 4.5.} Mercury 2 reaches an Agent-mode score of 39.22, compared with 40.67 in the published Claude Sonnet 4.5 result, whose score increases from 27.69 in Direct mode. Mercury 2 thus trails Claude Sonnet 4.5 by only 1.45 points under the SWE-QA-Pro Agent framework, so a leading closed-source dLLM reaches repository-level comprehension scores close to those of a leading closed-source AR LLM in this setting.

\leavevmode\ding{183}~\textbf{Repository tools raise the overall score of Mercury 2 on most questions.} Across the 259 questions scored in both modes, Mercury 2 improves from 29.98 in Direct mode to 39.22 in Agent mode, a gain of 9.24 points. The gain is broad rather than driven by a few questions: scores increase on 227 questions (87.6\%), remain unchanged on 8, and decline on 24.

\leavevmode\ding{184}~\textbf{The gains concentrate in correctness and completeness.} Correctness increases by 4.12 points and completeness by 3.48 points, whereas reasoning (+0.89), relevance (+0.71), and clarity (+0.04) change much less. Repository tools thus improve mainly the factual accuracy and information coverage of the answers rather than their presentation quality. Search, View, and read-only command-line tools give access to implementations and cross-file relations that are unavailable in Direct mode, and the dimensions that depend on such evidence are exactly those that improve most.

\begin{table}[t]
  \centering
  \caption{Mercury 2 performance by question type on the 259 questions
  scored in both Direct and Agent modes. $\Delta$ denotes Agent minus
  Direct.}
  \label{tab:rq5_question_types}
  \small
  \begin{tabular}{@{}lrrrr@{}}
    \toprule
    Question type & $N$ & Direct & Agent & $\Delta$ \\
    \midrule
    Where: Localization & 77 & 28.87 & 40.74 & +11.87 \\
    What: Factual      & 51 & 27.80 & 38.35 & +10.55 \\
    How: Procedural   & 67 & 29.79 & 39.27 & +9.48  \\
    Why: Causal       & 64 & 33.25 & 38.03 & +4.78  \\
    \midrule
    \textbf{Overall} & \textbf{259} & \textbf{29.98} & \textbf{39.22} & \textbf{+9.24} \\
    \bottomrule
  \end{tabular}
\end{table}

\leavevmode\ding{185}~\textbf{Causal questions benefit least from repository tools.} As shown in Table~\ref{tab:rq5_question_types}, the gain is largest for localization questions (+11.87), followed by factual (+10.55) and procedural (+9.48) questions, and is smallest for causal questions (+4.78). Repository tools therefore appear more effective at locating and assembling explicit code evidence than at resolving implicit causal relationships. Causal questions also have the highest Direct score among the four types (33.25), so less headroom remains for tool-based improvement.

\textbf{Interpretation.} The Agent workflow changes the evidence available to Mercury 2, and the gains follow the kind of evidence that tools can supply. Localization, factual, and procedural questions are answered by finding the right definition or call site, which Search and View provide directly. Causal questions ask why the code is designed as it is, and the answer is rarely written in any single file. These results show that a dLLM can operate reliably inside a multi-turn tool loop and turn retrieved evidence into substantially better answers, so diffusion decoding is compatible with agent-based repository comprehension.

\begin{answerbox}
\textbf{Answer to RQ5:} In agentic mode, the dLLM Mercury 2 reaches an overall SWE-QA-Pro score of 39.22, within 1.45 points of the published result of the AR model Claude Sonnet 4.5 (40.67) in the same framework, showing that a dLLM can work effectively inside a repository agent. Compared with direct answering, agentic mode raises the score of Mercury 2 from 29.98 and improves 87.6\% of the paired questions, with the gains concentrated in correctness and completeness. Causal questions benefit least, indicating that explaining implicit design rationales remains difficult even with access to the repository.
\end{answerbox}

\section{Discussion}\label{sec:discussion}

\subsection{Future Work}\label{sec:future-work}

The results point to four directions for further research on dLLMs for code comprehension, each starting from a specific observation in Section~\ref{sec:study-results}.

\textbf{Task- and cost-aware inference configuration.} RQ2 shows that no single configuration is optimal for every dLLM, task, and metric, and RQ3 shows that the step budget largely determines whether dLLMs are faster than AR decoding: at 16 steps, Stable-DiffCoder-8B-Instruct reaches approximately 300.913 tokens/s. Code-summary BLEU and ROUGE-L can prefer different lengths and step counts; random remasking often helps, while high temperatures impair the evaluated open models. One-factor sweeps leave interactions unmeasured. Methods that choose the generation length, step count, remasking strategy, and block length from input characteristics or model confidence could target a specified quality objective under a cost budget. Combining such methods with training-free caching~\cite{wu2025fastdllm,ma2025dkvcache} would show how much of the parallel-decoding advantage can be realized in practice.

\textbf{Adaptive output length for long documents.} In README generation, both systems stay in the low thousands of generated tokens as reference READMEs grow beyond 8K, alongside declining lexical overlap. Because a dLLM denoises a predefined output canvas, mechanisms that estimate the required length from the repository and plan section-level coverage before filling in content are a natural fit for long-document generation. Evaluating such mechanisms will require complementary measures of document organization, keyword coverage, repository-identifier coverage, and readability, alongside lexical overlap and blinded human assessment (Section~\ref{sec:evaluation-metrics}).

\textbf{dLLMs inside repository agents.} RQ5 shows that repository tools raise the SWE-QA-Pro score of Mercury 2 from 29.98 to 39.22, with the smallest gain on causal questions (+4.78). Agent strategies that gather evidence about design decisions and behavioral relationships across files could target this weakness. Evaluating open-source dLLMs as agents would also show whether the observed compatibility with repository tools extends beyond Mercury 2.

\textbf{Controlled comparisons between paradigms.} DiffuCoder-7B-cpGRPO outperforms Qwen2.5-Coder-7B-Instruct on both BLEU and ROUGE-L for code summarization and commit message generation. Although the two models share the Qwen2.5-Coder-7B base model, their post-training differs, so the observed advantage cannot be attributed to decoding alone. Extending such same-initialization pairs to other adapted dLLMs would help separate the effects of training and generation. If the advantages on dispersed evidence and on over-length inputs persist under these controls, systems that assign different stages of a comprehension task to AR and diffusion generation become a promising direction.

\subsection{Threats to Validity}\label{sec:threats}

\noindent\textbf{Inference configuration.}
RQ1 compares dLLMs under model-specific and task-specific configurations selected through RQ2 with AR baselines under fixed decoding configurations. All AR baselines use temperature zero to reduce sampling randomness. Prior work found no statistically significant performance differences across temperatures from 0.0 to 1.0 on the evaluated problem-solving tasks~\cite{renze-2024-effect}, providing empirical motivation for this choice without establishing its optimality for code understanding. Asymmetric tuning may therefore favor dLLMs.

Moreover, RQ2 uses one-factor-at-a-time (OFAT) sweeps to analyze parameter sensitivity and select the model-specific configurations used in RQ1, rather than performing a grid search over parameter combinations. Because these sweeps do not assess parameter interactions, combining individually preferred values does not guarantee a jointly optimal configuration~\cite{hutter2014importance}. For example, EntropyCache jointly searches an entropy threshold and a recent-token recomputation budget, showing that increasing the latter can partially offset the accuracy loss caused by aggressive thresholding~\cite{cheong2026entropycache}. However, these findings concern method-specific cache controls and cannot directly establish the interactions among the inference parameters evaluated here. Given the computational cost of joint configuration search, we restrict our analysis to OFAT sweeps and regard the configurations used in RQ1 as selected configurations rather than joint optima.

\noindent\textbf{External validity.} Some tasks are evaluated using only a small subset of the studied models. For RG, the selected benchmark pairs long README outputs with substantially longer repository inputs. These inputs exceed the usable context capacity of the smaller open-weight models considered in our study, restricting the evaluation to Mercury 2 and Claude Sonnet 4.5. The RG results therefore characterize these two closed-source models on the selected benchmark and may not generalize to smaller open-weight models or settings with shorter inputs. For RQA, evaluation requires both tool-calling capability and compatibility with a common agent framework. Tool-calling support in several smaller dLLMs relies on model-specific frameworks that are not directly compatible with our evaluation setup. We therefore select Mercury 2 as the diffusion model for this experiment. The RQA findings are consequently specific to Mercury 2 within the adopted agent framework; their generalizability to other dLLMs and agent frameworks remains to be evaluated.

\section{Conclusion}\label{sec:conclusion}

This paper presents an empirical study of diffusion large language models for code comprehension, covering task effectiveness, sensitivity to inference settings, inference efficiency, long inputs and outputs, and tool-enabled repository question answering. Across nine dLLMs, the model-macro relative gains over seven AR models are 19.7\% BLEU and 30.6\% ROUGE-L on CS, and 40.8\% and 46.8\% on CMG. Claude Sonnet 4.5 leads the reported CMG scores and CS BLEU; DreamOn-v0-7B leads CS ROUGE-L. Among the open-weight short-context models, LLaDA-1.5 and Dream-v0-Instruct-7B achieve overall sample-weighted BLEU scores of 0.2568 and 0.2404 on \textsc{CU\_SA}, compared with 0.0276 for Llama-2-7b-chat-hf, and retain extraction capability beyond their respective nominal context windows.

In the CS and CMG sensitivity check, sharing settings across Java and Python preserved most model rankings, even though individual scores and remasking effects sometimes differed by language.

These advantages come with conditions. Code-summary generation length and diffusion-step preferences depend on the model and metric; random remasking benefits most evaluated open models, but high temperatures reduce their scores and block-length effects vary by architecture. Parallel generation becomes faster than cached AR decoding with small step budgets, reaching approximately 300.913 tokens/s for Stable-DiffCoder-8B-Instruct at 16 steps, whose quality must be assessed against the task-specific objective. When the full input fits into the context window, the proprietary AR model Claude Sonnet 4.5 remains more accurate than Mercury 2 on long code. In README generation, Claude Sonnet 4.5 leads on BLEU, ROUGE-L, and keyword coverage, whereas Mercury 2 achieves higher sample-weighted structural similarity, code consistency, and surface readability. Both models under-generate the longest reference documents, and Mercury 2's readability varies sharply across runs at 16K. Repository tools raise the SWE-QA-Pro score of Mercury 2 from 29.98 to 39.22, bringing it close to the published Claude Sonnet 4.5 result, while causal questions remain the hardest. Overall, the results support dLLMs for code comprehension, with especially promising behavior on change descriptions and long inputs under limited context. The future directions in Section~\ref{sec:future-work} target configuration, inference cost, long outputs, and repository agents.

\bibliographystyle{ACM-Reference-Format}
\bibliography{references}

\end{document}